\pdfoutput=1
\documentclass[aps,prx,reprint,twocolumn,floatfix,superscriptaddress,amsmath,amssymb,amsfonts,nofootinbib,balancelastpage,noeprint]{revtex4-2}

\usepackage{xcolor}
\usepackage{graphicx}
\usepackage{placeins}
\usepackage{hyperref}
\hypersetup{colorlinks=true, linkcolor=blue, citecolor=blue, filecolor=blue, urlcolor=blue, breaklinks=true, unicode=true, pdftitle={Programmable Frustrated XY Magnets on a Superconducting Quantum Processor}, pdfauthor={Andreas Feuerpfeil, Johannes Motruk, Dmitry Abanin, Nikita Astrakhantsev}, pdfsubject={Condensed Matter Physics}, pdfdisplaydoctitle=true}
\usepackage{tabularray}
\UseTblrLibrary{booktabs}

\usepackage{orcidlink}
\usepackage{zref-clever}
\zcsetup{cap,abbrev,nameinlink=false,comp,namesep={\,}}

\zcRefTypeSetup{equation}{name-sg = equation, name-pl = equations, name-sg-ab = eq., name-pl-ab = eqs.}
\zcRefTypeSetup{figure}{name-sg = figure, name-pl = figures, name-sg-ab = fig., name-pl-ab = figs.}
\zcRefTypeSetup{appendix}{name-sg = appendix, name-pl = appendices, name-sg-ab = app., name-pl-ab = apps.}
\zcRefTypeSetup{section}{name-sg = section, name-pl = sections, name-sg-ab = sec., name-pl-ab = secs.}
\zcRefTypeSetup{table}{name-sg = table, name-pl = tables, name-sg-ab = tab., name-pl-ab = tabs.}

\newcommand{\eqnref}[1]{\zcref{#1}}

\newcommand{\smfirst}[1]{Supplemental Material (SM)\,\cite{SM}, Sec.\,\ref{#1}}
\newcommand{\smref}[1]{SM, Sec.\,\ref{#1}}

\newcommand{\smsec}[1]{Sec.\,\ref{#1}}

\makeatletter
\newcount\SM@maxcite \newcount\SM@mainmax
\let\SM@orig@NATsplit\NAT@split
\def\NAT@split#1#2#3#4#5@@{\SM@orig@NATsplit{#1}{#2}{#3}{#4}{#5}@@\SM@track}
\def\SM@track{\ifnum\NAT@num>\SM@maxcite\global\SM@maxcite=\NAT@num\relax\fi}
\newcommand{\SMmarkmain}{\global\SM@mainmax=\SM@maxcite}
\newcommand{\SMmarkstart}{%
  \begingroup\@tempcnta=\SM@mainmax\advance\@tempcnta\@ne
  \immediate\write\@auxout{\string\gdef\string\SMincludes{%
    \ifnum\@tempcnta<\SM@maxcite, which includes Refs.\string\,[\the\@tempcnta--\the\SM@maxcite]\else
    \ifnum\@tempcnta=\SM@maxcite, which includes Ref.\string\,[\the\@tempcnta]\fi\fi}}%
  \endgroup}
\providecommand{\SMincludes}{}
\makeatother
\newcommand{\tabref}[1]{\zcref{#1}}

\newcommand{\hiddenlink}[2]{\hyperref[#1]{#2}}
\NewDocumentCommand{\figref}{ o m }{%
    \IfNoValueTF{#1}%
        {Fig.\,\ref{#2}}%
        {Fig.\,\ref{#2}#1}%
}
\NewDocumentCommand{\Figref}{ o m }{%
    \IfNoValueTF{#1}{Figure\,\ref{#2}}{Figure\,\ref{#2}#1}%
}

\makeatletter
\newcommand{\alsolabel}[1]{\ltx@label{#1}}
\makeatother

\begin{document}
\title{Programmable Frustrated XY Magnets on a Superconducting Quantum Processor}
\author{Andreas Feuerpfeil\,\orcidlink{0009-0001-0436-0332}}
\author{Johannes Motruk\,\orcidlink{0000-0003-4088-8529}}
\author{Dmitry Abanin\,\orcidlink{0000-0002-2461-0271}}
\author{Nikita Astrakhantsev\,\orcidlink{0000-0001-6059-1867}}
\affiliation{Google Quantum AI}
\date{\today}

\begin{abstract}
Frustrated magnets can host quantum spin liquids, yet observing them in crystals is challenging due to fixed couplings, disorder, and phonons. Superconducting processors can realize spin Hamiltonians, but nearest-neighbor wiring has so far largely limited them to XY models on square lattices. Here we propose far-detuned transmons as virtual interaction mediators, turning square-grid processors into programmable frustrated XY magnets that sweep continuously across square $J_1$--$J_2$, anisotropic triangular, and breathing-kagome lattices. Quasi-adiabatic ramps from digitally prepared singlet dimers reach low-energy states within experimental coherence times. We simulate dynamical susceptibilities along these sweeps, sharpening three open questions: (i) whether the square-to-triangular transition hosts a deconfined quantum critical point, (ii) whether continua above the magnons stem from multi-magnon scattering or 1D spinon remnants in anisotropic triangular systems, and (iii) whether the kagome lattice hosts a gapless or gapped spin liquid. Because ramp duration and conserved magnetization independently set temperature and effective field, $> 200$-transmon processors can distinguish these competing states via finite-temperature dynamics and calorimetry beyond the reach of 1D tensor networks for systems with $\geq 48$ data qubits.
\end{abstract}

\maketitle

\section{Introduction}\label{sec:intro}
In frustrated quantum magnets, competing interactions can suppress magnetic order and stabilize spin liquids with fractionalized spinon excitations~\cite{Anderson1973Resonating,Balents2010Spin,Savary2016Quantum,Zhou2017Quantum,Broholm2020Quantum}. Neutron scattering has revealed continua consistent with fractionalization in the anisotropic triangular magnet $\mathrm{Cs_2CuCl_4}$~\cite{Coldea2003Extended} and the kagome compounds herbertsmithite~\cite{Han2012Fractionalized,Norman2016Colloquium} and $\mathrm{YCu_3(OH)_{6.5}Br_{2.5}}$~\cite{Zeng2024Spectral}. However, lattice phonons and structural disorder obscure low-temperature spectra and thermal transport in these and related candidates such as Zn-barlowite~\cite{Norman2016Colloquium,Zeng2024Spectral,Hong2022Heat,Smaha2020Materializing,Wang2021Emergence}. Classical simulations face comparable limitations: frustration induces a sign problem in quantum Monte Carlo~\cite{Troyer2005Computational}, and thermal volume-law entanglement restricts finite-temperature tensor-network dynamics~\cite{Karrasch2012Finite}.

Quantum simulators provide clean spin Hamiltonians, but platforms differ in their \emph{in situ} tunability. Shaken optical lattices have emulated frustrated triangular magnetism~\cite{Struck2011Quantum}, but in a weakly interacting superfluid regime on a geometry fixed by the optical lattice. Rydberg tweezer arrays have realized the dipolar kagome XY antiferromagnet~\cite{Bornet2026Dirac} proposed to host a Dirac spin liquid~\cite{Bintz2024Dirac}, yet their interactions are set by the atom positions and include long-range dipolar tails~\cite{Browaeys2020Many}, and staggered product-state ramps there stall at $T \approx 0.55\,J$, where $J$ is the nearest-neighbor exchange~\cite{Fitzner2026Thermometry}. Superconducting processors, in contrast, combine local XY exchange at leading order, \emph{in situ} tunable couplers, and local $Z$-field control, so that couplings can be reshaped continuously during coherent evolution after digital gates have prepared tailored initial states. Recent experiments on such analog--digital devices have studied thermalization~\cite{Andersen2025Thermalization} and magnon spectra~\cite{andersen2026precisionquantumsimulationmagnon}, but nearest-neighbor wiring has restricted them to square grids~\cite{Google2025Quantum}, where frustration has been confined to synthetic gauge fields~\cite{Rosen2024Synthetic}.

Here we propose using a far-detuned subset of native transmons as virtual mediators, turning a square-grid processor into a programmable frustrated XY magnet. A single device can then sweep continuously across square $J_1$--$J_2$, anisotropic triangular, and breathing-kagome geometries while ramp duration and conserved magnetization provide knobs to tune temperature and effective magnetic field.

Continuous \emph{in situ} tuning between these known limits, together with independent control of temperature, opens experimental access to central questions left unresolved by fixed crystal couplings. (i)~Tuning from the $J_2/J_1 = 1/2$ square-lattice valence-bond crystal (VBC) toward the $120^\circ$-ordered triangular lattice tests whether these two phases, which break distinct symmetries, are separated by a weakly first-order transition, a deconfined critical point, or an intervening spin liquid, mirroring the open debate on the square $J_1$--$J_2$ lattice~\cite{Senthil2004Deconfined,Gong2014Plaquette,Tang2013Confinement,Hu2013Direct,Shao2017Nearly,Ferrari2018Spectral,Wang2018Critical,Ferrari2020Gapless,Nomura2021Dirac,Liu2022Gapless,Feuerpfeil2026Deconfined,Feuerpfeil2026Higgs}. (ii)~In anisotropic triangular magnets, frustrated zigzag exchange protects low-energy weight at the chain zone boundary $\mathrm{M}$ well into the two-dimensional (2D) crossover and splits intermediate-coupling spectra into upper and lower branches; this persistent $\mathrm{M}$-point weight, the mid-spectrum depletion, and the broad continua above the $120^\circ$ magnons may arise from multi-magnon scattering or from remnants of one-dimensional (1D) spinons on weakly coupled chains~\cite{Kohno2007Spinons,Zheng2006Anomalous,Chernyshev2009Spin}; on such chains, ballistic 1D spin transport~\cite{Karrasch2012Finite} crosses over to diffusion under finite interchain coupling and temperature. (iii)~On the kagome lattice, where numerical studies show the zero-field XY spin liquid is adiabatically connected to its Heisenberg counterpart~\cite{He2015Distinct,Hu2015Variational}, competing proposals favor a gapless $\mathrm{U}(1)$ Dirac~\cite{Ran2007Projected,Iqbal2013Gapless,Liao2017Gapless,He2017Signatures,Zhu2019Identifying} or gapped $\mathbb{Z}_2$ spin liquid~\cite{Jiang2008DMRG,Yan2011Spin,Depenbrock2012Nature,Jiang2012Gapped}, with exact diagonalization and series expansions leaving the low-energy spectrum and competing valence-bond order unresolved~\cite{Singh2007Ground,Lauchli2009Dynamical,Lauchli2019S}. Low-temperature spectra, heat capacity, and thermal transport can distinguish these scenarios by testing whether gapless, mobile spinons govern the low-energy response~\cite{Hermele2008Properties,Ran2009Spontaneous}.

\begin{figure}[tbp]
    \centering
    \includegraphics[width=\columnwidth]{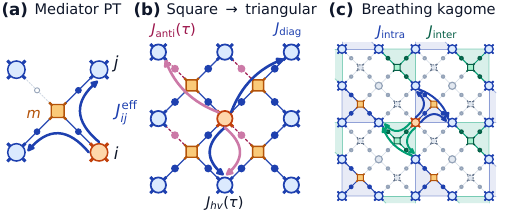}
    \caption{\textbf{Mediator-engineered frustrated lattices on a square transmon grid.} Light-blue circles mark data qubits (reference site $i$ in peach), squares mark detuned mediators, and filled colored dots mark active couplers (hollow gray when off). (a)~Virtual hopping via mediator $m$ generates an effective exchange $J^{\mathrm{eff}}_{ij}$ (blue arrows), whereas turning a coupler off blocks hopping along that link. (b)~Rotated square-to-triangular sublattice: scaling one coupler per mediator by $1-\tau$ (pink dots on dashed links; pink arrows) tunes $J_{\mathrm{anti}}(\tau) = (1-\tau)J$ and $J_{hv}(\tau) = (2-\tau)J$ relative to untuned $J_{\mathrm{diag}} = J$ (blue), allowing continuous tuning between the square $J_1$--$J_2$ and triangular lattices. (c)~Breathing kagome after decoupling unused qubits and mediators (gray): amber mediators (blue bonds) and mint mediators (green bonds) independently tune $J_{\mathrm{intra}}$ and $J_{\mathrm{inter}}$.}
    \label{fig:lattices}
\end{figure}

\section{Frustrated lattices from a square grid}\label{sec:med}
Unlike circuit-QED approaches that add multimode resonator lattices~\cite{OBrien2026Circuit} or driven circuit elements~\cite{Sameti2019Floquet}, we propose achieving tunable frustration on a square-grid superconducting processor using only native transmons~\cite{Koch2007Charge} and tunable couplers~\cite{Yan2018Tunable}. Partitioning the square grid into a checkerboard of mutually resonant hard-core spin-$1/2$ data qubits and far-detuned mediators leaves each mediator coupled to four surrounding qubits, see \figref[a]{fig:lattices}. Eliminating every mediator via a second-order Schrieffer--Wolff transformation~\cite{Bravyi2011Schrieffer} gives
\begin{equation}
\begin{aligned}
H_{\mathrm{XY}} &= \sum_{i<j} J^{\mathrm{eff}}_{ij}\bigl(S_i^x S_j^x + S_i^y S_j^y\bigr),\\
J^{\mathrm{eff}}_{ij} &= -\sum_{m} \frac{2g_{im}g_{jm}}{\Delta_m},
\end{aligned}
\label{eq:med-hxy}\alsolabel{eq:med-jeff}
\end{equation}
summed over shared mediators with $\hbar = k_B = 1$, $S_i^\alpha = \tfrac{1}{2}\sigma_i^\alpha$, qubit--mediator swap coupling $g_{im}(S_i^+ S_m^- + \mathrm{h.c.})$, and detuning $\Delta_m \equiv \omega_m - \omega_{\mathrm{data}}$, omitting Lamb shifts that are uniform or compensated by local $Z$ control. Red detuning, $\Delta_m < 0$, yields antiferromagnetic couplings, while tunable couplers can vary the coupling strengths \emph{in situ}, see \smfirst{sec:sm-lattices}.

The data qubits form a $45^\circ$-rotated square sublattice in which nearest neighbors share two mediators and diagonal next-nearest neighbors share one, see \figref[b]{fig:lattices}. Uniform settings $g_{im} = g$ and $\Delta_m = \Delta$ define the single-mediator exchange scale $J \equiv -2g^2/\Delta$, giving $J_1 = 2J$ and $J_2 = J$ at the maximally frustrated ratio $J_2/J_1 = 1/2$.

Varying $g_{im}$ at fixed $\Delta$, experimentally realized by tunable couplers, deforms this lattice continuously. Scaling one fixed-orientation coupler per mediator by $1-\tau$ suppresses one diagonal bond while reducing nearest-neighbor bonds from $2J$ to $(2-\tau)J$, interpolating from the square $J_1$--$J_2$ lattice at $\tau = 0$ to an isotropic triangular lattice at $\tau = 1$. From $\tau = 1$, scaling the opposite coupler by $\lambda \in [0,1]$ weakens interchain bonds $J' = \lambda J$ between diagonal chains, tuning across anisotropic triangular magnets to decoupled chains at $\lambda = 0$~\cite{Coldea2003Extended}.

Decoupling one quarter of the data qubits and half of the mediators by setting $g_{im} = 0$ isolates the kagome sublattice of \figref[c]{fig:lattices}. Separate mediators host the intratrimer up triangles and intertrimer down triangles, and adjusting $g_{\mathrm{inter}} \le g_{\mathrm{intra}}$ at uniform $\Delta$ tunes $J_{\mathrm{inter}}/J_{\mathrm{intra}} = (g_{\mathrm{inter}}/g_{\mathrm{intra}})^2$ continuously from the isotropic limit to isolated trimers, crossing the breathing regime of vanadium oxyfluoride~\cite{Clark2013Gapless,Orain2017Nature} toward strongly trimerized magnets~\cite{Sheckelton2012Possible}. Selective coupler tuning, qubit depletion, and direct couplers likewise access checkerboard, Shastry--Sutherland, maple-leaf, honeycomb, and Lieb geometries, while blue-detuned, $\Delta_m > 0$, or mixed-sign couplings imprint static $0/\pi$ fluxes without parametric driving~\cite{Roushan2017Chiral,Rosen2024Synthetic}, see \smref{sec:sm-lattices}.

For blue-detuned couplings, $\Delta > 0$, at $|\Delta|/g = 5$, comparing the ground-state density-matrix renormalization group (DMRG) wavefunctions with explicit mediators up to $N = 100$ data qubits against the effective square-lattice $J_1$--$J_2$ XY model from second-order perturbation theory gives a per-site fidelity exceeding $99.9\%$ once virtual mediator excitations are projected out. On the antiferromagnetic red-detuned side, destructive interference on each mediator further suppresses virtual occupation, while fourth-order processes renormalize the XY energy scale and introduce subleading interactions, see \smref{sec:sm-pt}.

\section{Quasi-adiabatic state preparation}\label{sec:prep}
\begin{figure}[tbp]
    \centering
    \includegraphics[width=\columnwidth]{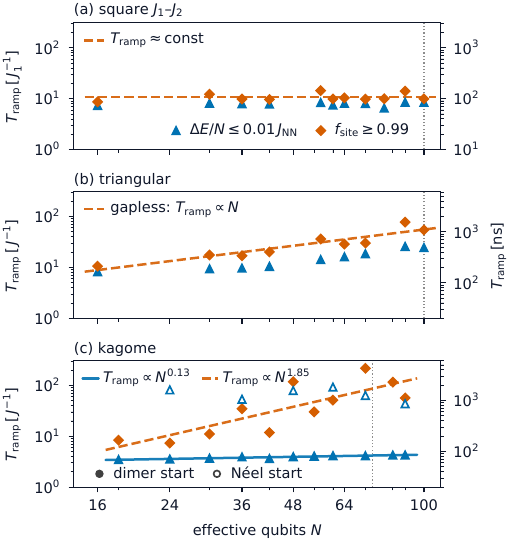}
    \caption{\textbf{Quasi-adiabatic state preparation.} Fastest ramp duration $T_{\mathrm{ramp}}$ across tested schedules versus data-qubit count $N$ on the (a)~square $J_1$--$J_2$, (b)~triangular, and (c)~kagome lattices. Symbols and fit curves follow the panel legends; vertical dotted lines mark $200$-qubit checkerboard limits, and right axes convert to $\mathrm{ns}$ using the bare second-order couplings of the text. On kagome, open triangles show N\'eel starts for $\Delta E/N \le 0.01\,J_{\mathrm{NN}}$; none reach $f_{\mathrm{site}} \ge 0.99$ up to $T_{\mathrm{ramp}} = 100/J$.}
    \label{fig:ramps}
\end{figure}

Accessing low-energy many-body physics in these effective frustrated XY models requires preparing states with low residual energy and high ground-state fidelity. For $N$ data qubits, we track two convergence criteria: residual energy density $\Delta E/N = (\langle H_{\mathrm{XY}}\rangle - E_0)/N \le 0.01\,J_{\mathrm{NN}}$ above the ground-state energy $E_0$, and per-site fidelity $f_{\mathrm{site}} = P^{1/N} \ge 0.99$, where $P$ is the weight in the ground-state manifold. Here $J_{\mathrm{NN}} = J_1$ on the square lattice and $J_{\mathrm{NN}} = J = J_1/2$ on the isotropic triangular and kagome lattices, see \figref{fig:ramps}.

We propose quasi-adiabatic coupler ramps of duration $T_{\mathrm{ramp}}$~\cite{Albash2018Adiabatic} starting from a singlet-dimer covering that is digitally prepared~\cite{Andersen2025Thermalization} via a single layer of mediated two-qubit gates before ramping on the remaining couplers. Alongside linear sweeps, we accelerate convergence using smoothed polynomial and local-adiabatic ramps~\cite{Roland2002Quantum,Gu2009Fidelity,Kim2024Variational} shaped by the ground-state fidelity susceptibility obtained from DMRG simulations on smaller clusters.

At $|\Delta|/g = 5$, with $g/2\pi = 20\,\mathrm{MHz}$~\cite{Andersen2025Thermalization} and $\Delta/2\pi = -100\,\mathrm{MHz}$, \eqnref{eq:med-hxy} gives $J_1/2\pi = 16\,\mathrm{MHz}$ on the square lattice and $J/2\pi = 8\,\mathrm{MHz}$ on the triangular and kagome lattices. For a $200$-qubit checkerboard with $N \sim 100$, $100$, and $75$ data qubits on the square, triangular, and kagome lattices, respectively, bare second-order scaling yields ramp times from $\sim 83\,\mathrm{ns}$ to $\sim 1.7\,\mu\mathrm{s}$, well below demonstrated tens-of-microsecond Willow processor single-qubit coherence times~\cite{Google2025Quantum}, see \figref{fig:ramps}.

Size scaling in \figref[a--c]{fig:ramps} reflects each phase's low-energy spectrum: the gapped square VBC~\cite{Chan2023Plaquette} keeps both criteria nearly size-independent at $\sim 100\,\mathrm{ns}$, and gapless Goldstone modes of triangular $120^\circ$ order~\cite{Chernyshev2009Spin,Ghioldi2015Magnons} drive linear $T_{\mathrm{ramp}} \propto N$ scaling to $\sim 1\,\mu\mathrm{s}$ at $N = 100$. Kagome's low-energy manifold~\cite{He2015Distinct,Hu2015Variational} meets the energy threshold in $\sim 83\,\mathrm{ns}$, but exhibits fidelity ramp times that grow with $N$ and reach $\sim 1.7\,\mu\mathrm{s}$ at $N = 75$. Reaching $\Delta E/N \le 0.01\,J_{\mathrm{NN}}$ accesses effective temperatures $T_{\mathrm{eff}} \lesssim 0.16\,J_{\mathrm{NN}}$ across all three lattices, and an intermediate $1\,\mu\mathrm{s}$ kagome ramp reaches $\sim 0.02\,J$, well below the staggered-ramp floor in Rydberg arrays, see \smref{sec:sm-state-prep}.

Finally, comparing against N\'eel-state ramps on kagome in \figref[c]{fig:ramps} demonstrates why digital dimer preparation is essential. Although both starts lie in the conserved $S^z_{\mathrm{tot}} = 0$ sector, only singlet dimers share the ground state's global spin-flip parity $\mathcal{P}_x = \prod_i (2S_i^x)$, whereas a staggered $Z$ pinning field initializes a parity-mixed N\'eel state and explicitly breaks $\mathcal{P}_x$. Combined with higher initial energy, this parity mixing requires more than $10\times$ longer ramps to reach the same energy density and prevents N\'eel starts from reaching $f_{\mathrm{site}} \ge 0.99$, see \smref{sec:sm-state-prep}.

\begin{figure*}[tbp]
    \centering
    \includegraphics[width=\textwidth]{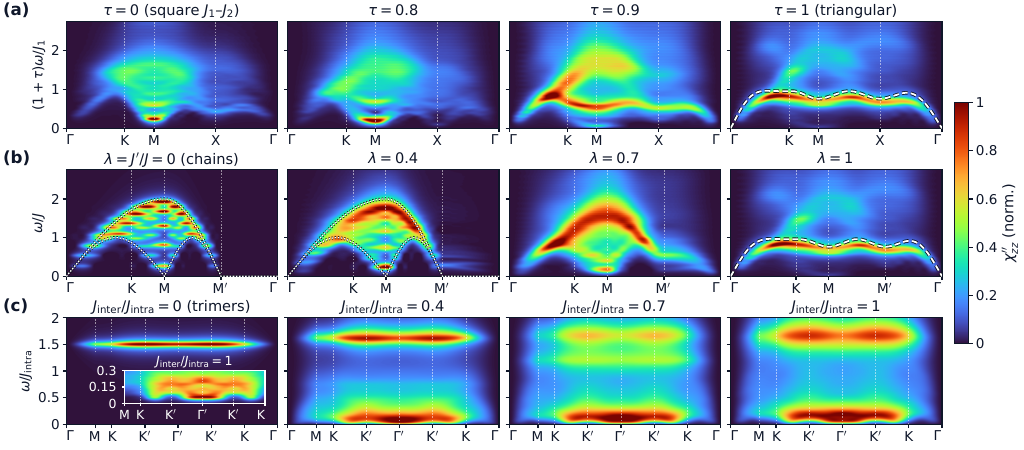}
    \caption{\textbf{\textit{In situ} tuning of structure factors.} Per-panel normalized zero-temperature longitudinal susceptibilities $\chi''_{zz}(\mathbf{q},\omega)$ along the three tunable paths. (a)~Square-to-triangular sweep on $10\times 10$ clusters ($\mathrm{K}$ on $\Gamma$--$\mathrm{M}$) from the $J_2/J_1 = 1/2$ VBC at $\tau = 0$ to the triangular lattice at $\tau = 1$, showing $\mathrm{M}$-mode softening and the emergence of $120^\circ$ magnons matching the white dashed $\mathcal{O}(1/S)$ XY spin-wave dispersion~\cite{Chernyshev2009Spin}. (b)~Chain-to-triangular sweep on $10\times 10$ clusters from decoupled $L = 10$ XX chains ($\lambda = 0$) to the isotropic triangular lattice ($\lambda = 1$); white dotted lines mark the two-spinon continuum bounds at $\lambda = 0$ and $0.4$~\cite{Muller1981Quantum}, while a broad high-energy continuum persists above the $\lambda = 1$ magnons. (c)~Breathing kagome on $6\times 5$ clusters ($N = 90$), where finite $J_{\mathrm{inter}}$ broadens the isolated-trimer ground-state manifold into a low-frequency continuum; the $J_{\mathrm{inter}}/J_{\mathrm{intra}} = 1$ inset, shown in the $J_{\mathrm{inter}} = 0$ panel, reveals softening at $\Gamma'$ and at the midpoint between $\mathrm{K}$ and $\mathrm{K}'$.}
    \label{fig:spinons}
\end{figure*}

\section{Probing frustration and spin liquids via \texorpdfstring{\emph{in situ}}{in situ} spectroscopy}\label{sec:sqtri}
On superconducting hardware, weak local pulses on bulk qubits followed by free evolution and full-register readout directly measure the longitudinal dynamical susceptibility $\chi''_{zz}(\mathbf{q},\omega)$~\cite{Knap2013Probing,Andersen2025Thermalization,andersen2026precisionquantumsimulationmagnon}. We simulate these zero-temperature spectra along the three tuning paths of \figref{fig:lattices}, see \figref{fig:spinons}.

Along the square-to-triangular sweep in \figref[a]{fig:spinons}, the $J_2/J_1 = 1/2$ plaquette VBC hosts a sharp gapped peak at $\mathrm{M}$~\cite{Chan2023Plaquette,Zhitomirsky1996Valence,Doretto2014Plaquette} that softens with increasing $\tau$ until $120^\circ$ magnons emerge across the finite-cluster crossover $\tau_c \approx 0.8$--$0.95$~\cite{Chernyshev2009Spin,Ghioldi2015Magnons}. Because the VBC and $120^\circ$ phases break distinct symmetries, conventional Ginzburg--Landau theory forbids a generic continuous transition. Clusters up to $N = 100$ cannot yet discriminate the competing transition scenarios of question~(i), see \smref{sec:sm-lines-ab}.

Sweeping $\lambda = J'/J$ from decoupled 1D XX chains hosting two-spinon excitations ($\lambda = 0$)~\cite{Muller1981Quantum} toward $120^\circ$ N\'eel order on the isotropic triangular lattice ($\lambda = 1$) tracks the breakdown of the weakly coupled 1D spinon description~\cite{Starykh2007Ordering,Kohno2007Spinons,Yunoki2006Two,Heidarian2009Spin}, see \figref[b]{fig:spinons}. Frustrated zigzag exchange cancels the leading interchain coupling at the chain zone boundary $\mathrm{M}$, keeping low-energy $\mathrm{M}$-point weight robust deep into the 2D crossover; by $\lambda = 0.7$, spectral weight disappears from the middle of the $(\mathbf{q},\omega)$ continuum while surviving on the upper arch and on the lower branch near $\mathrm{M}$, before $120^\circ$ order sets in and a broad high-energy continuum persists above the $\lambda = 1$ magnon branch. This dimensional crossover sharpens question~(ii): how far beyond the leading-order zigzag cancellation low-energy $\mathrm{M}$-point weight survives, what depletes the mid-frequency spectrum into split upper and lower branches around $\lambda \sim 0.7$, and whether the high-energy features above the $\lambda = 1$ magnons reflect multi-magnon continua or 1D two-spinon remnants~\cite{Zheng2006Anomalous,Ferrari2019Dynamical,Drescher2023Dynamical}, see \smref{sec:sm-lines-ab}.

Along the breathing-kagome path $J_{\mathrm{inter}}/J_{\mathrm{intra}}$ in \figref[c]{fig:spinons}, isolated trimers at $J_{\mathrm{inter}} = 0$ host a degenerate chiral ground-state manifold and only a gapped excitation in $\chi''_{zz}$. Weak intertrimer exchange $J_{\mathrm{inter}} \ll J_{\mathrm{intra}}$ lifts this degeneracy, as in effective trimer models of the Heisenberg case~\cite{Mila1998Low,Zhitomirsky2005Effective}, spreading spectral weight into a broad low-frequency continuum without sharp magnon branches even at small $J_{\mathrm{inter}}$. The absence of sharp magnon branches agrees with our finite-size scaling up to $N = 75$, which rules out strong magnetic or dimer order, and with spin liquids persisting down to strong breathing in both XY~\cite{Casper2021Breathing} and Heisenberg models~\cite{Schaffer2017Quantum,Repellin2017Stability,Iqbal2018Persistence,Iqbal2020Gapped,Jahromi2020Breathing} before nematic or valence-bond order competes, see \smref{sec:sm-kagome}.

At the isotropic limit $J_{\mathrm{inter}}/J_{\mathrm{intra}} = 1$, a $\mathrm{U}(1)$ Dirac spin liquid predicts a two-spinon continuum in $\chi''_{zz}$ with Dirac cones at the extended-zone points $\Gamma'$ and midway between $\mathrm{K}$ and $\mathrm{K}'$~\cite{Zhu2019Identifying}. Despite finite-size and resolution limits, the low-frequency inset of \figref[c]{fig:spinons} reveals softening at both momenta instead of a single magnon branch, leaving the distinction between gapless and gapped spin-liquid candidates in question~(iii) to finite-temperature probes.

\begin{figure}[tbp]
    \centering
    \includegraphics[width=\columnwidth]{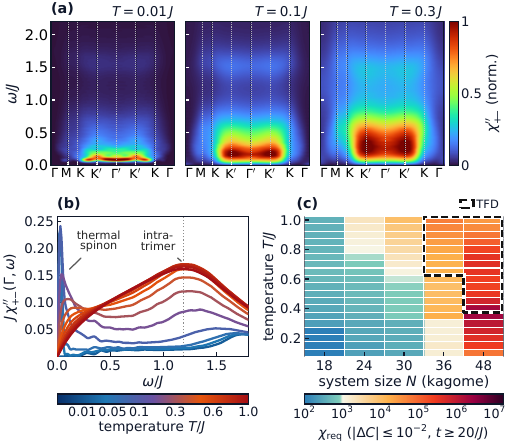}
    \caption{\textbf{Finite-temperature kagome spectral functions and tensor-network breakdown.} (a)~In-plane susceptibility $\chi''_{+-}(\mathbf{q},\omega)$ on the periodic $N = 36$ kagome torus, showing thermal broadening along $\mathrm{K}'$--$\Gamma'$--$\mathrm{K}'$. (b)~Unnormalized $\Gamma$-point cuts $J\chi''_{+-}(\Gamma,\omega)$. Low-frequency weight at $\omega \lesssim 0.4\,J$, interpreted as thermally excited spinons assuming a spin-liquid ground state, is suppressed at $T = 0.01\,J$ and peaks near $T \sim 0.05$--$0.1\,J$; at higher $T$, an intratrimer peak emerges near $1.2\,J$, marked by the dotted line. (c)~Extrapolated minimum bond dimension $\chi_{\mathrm{req}}$ for post-ramp TDVP or purified TFD evolution to capture $\langle \sigma^z_i(t)\sigma^z_j(0)\rangle$ within $10^{-2}$ up to $t = 20/J$; the dashed outline marks where TFD lowers $\chi_{\mathrm{req}}$.}
    \label{fig:finiteT}
\end{figure}

\section{Finite-temperature spectra, tensor-network limits, and calorimetry}\label{sec:finiteT}
Varying ramp duration grants direct experimental access to finite temperatures on kagome. Because total-$S^z$ conservation enforces $\chi''_{zz}(\Gamma,\omega) = 0$, probing uniform excitations at $\Gamma$ requires the in-plane susceptibility $\chi''_{+-}(\mathbf{q},\omega)$, measured via weak in-plane pulses. Thermal pure-state simulations based on quantum typicality on $N = 36$ sites show that this spectrum changes markedly with temperature: along $\mathrm{K}'$--$\Gamma'$--$\mathrm{K}'$, the continuum broadens yet stays concentrated at low energies up to $T \sim J/3$, while $\Gamma$-point cuts develop low-frequency weight from thermally excited spinons, assuming a spin-liquid ground state, before yielding at higher temperatures to a broad intratrimer peak near $\omega \approx 1.2\,J$, see \figref[a,b]{fig:finiteT} and \smref{sec:sm-kagome}. Finite-size level spacing and thermal broadening on $N \le 36$ clusters prevent resolving the asymptotic low-frequency scaling of $\chi''_{+-}$. Distinguishing a gapless $\mathrm{U}(1)$ Dirac spin liquid, whose linear density of states $\nu(\varepsilon) \propto |\varepsilon|$ controls both the low-frequency spectral weight and the low-temperature heat capacity, from a gapped $\mathbb{Z}_2$ phase in question~(iii) therefore requires larger arrays, where shrinking finite-size gaps expose these thermally populated excitations to spectroscopy, calorimetry, and transport.

While this finite-temperature regime hosts the spectral and thermodynamic signatures needed to distinguish candidate kagome spin liquids, extending beyond small exact-diagonalization clusters defeats one-dimensional tensor networks, see \figref[c]{fig:finiteT}. Post-ramp pure states carry volume-law entanglement $S_{\mathrm{half}} \approx (N/2)\,s(T)$, with per-site entropy $s(T)$, whereas purified thermofield-double (TFD) states start from area-law entanglement that grows rapidly in real time~\cite{Karrasch2012Finite}. Both post-ramp time-dependent variational principle (TDVP) and TFD dynamics therefore break down as system size and time increase, even at $N = 48$ for $t = 20/J$. Imaginary-time TFD cooling for the zero-field heat capacity $C(T,0)$ also fails to converge on wider clusters at low temperatures, see \smref{sec:sm-horizon}. Thermal tensor networks~\cite{Chen2018Exponential} and high-temperature or Pauli-propagation methods~\cite{Burkard2026Dynamic,Begusic2025Real} remain complementary benchmarks for thermodynamics and for high-temperature or short-time dynamics, leaving long-time dynamics and transport at low-to-intermediate temperatures on large kagome arrays as the regime where hardware is needed.

Unlike crystal probes that must subtract large phonon backgrounds~\cite{Hofmann2001Strong}, superconducting processors isolate purely magnetic calorimetry and thermal transport. Varying ramp duration across conserved $S^z_{\mathrm{tot}}$ sectors together with independent thermometry, such as spectral detailed balance, determines the entropy, effective magnetic field $h$, and heat capacity $C(T,h)$ from exact infinite-temperature baselines, while locally heated stripes track magnetic heat transport, see \smref{sec:sm-calorimetry}. Tracking $C(T,h)$ and thermal transport between the finite-size-gap scale and the broad bulk maximum of the kagome specific heat tests whether zero-field $C(T,0)$ follows the $T^2$ law of a gapless $\mathrm{U}(1)$ Dirac spin liquid or exponential spin-gap suppression~\cite{Ran2007Projected,Hermele2008Properties}, and whether finite fields induce $C \propto |h|\,T$ spinon Fermi pockets or in-plane order~\cite{Ran2009Spontaneous}.

\section{Outlook}\label{sec:outlook}
With far-detuned transmon mediators, a single square-grid superconducting processor realizes frustrated XY magnets with \emph{in situ} tunable geometry and quasi-adiabatic access to low-energy states, see Figs.\,\ref{fig:lattices} and \ref{fig:ramps}. Our finite-cluster spectra pose questions (i)--(iii) concretely along all three tuning paths, while resolving them requires wider 2D arrays, finite temperatures, or evolution times where 2D area-law scaling, thermal volume-law entanglement, and real-time entanglement growth defeat 1D tensor networks, see Figs.\,\ref{fig:spinons} and \ref{fig:finiteT}.

Future $> 200$-transmon processors open a direct experimental route beyond the 1D tensor-network horizon of \figref[c]{fig:finiteT}. Larger 2D arrays can address question~(i) through finite-temperature critical behavior, following how the square-to-triangular $\mathrm{M}$-mode softening evolves with temperature and system size past quasi-1D DMRG width limits. Spectroscopy and spin transport along the chain-to-triangular path test question~(ii), following how persistent $\mathrm{M}$-point weight and split upper and lower spectral branches evolve with interchain coupling while ballistic 1D flow crosses over to diffusion. On kagome, pairing $C(T,h)$ and field-dependent spectra with purely magnetic thermal transport resolves question~(iii) by testing whether low-energy excitations are mobile and gapless or localized and gapped, free of the phonon and disorder ambiguities that complicate the interpretation of triangular organic salts~\cite{Yamashita2010Highly,BourgeoisHope2019Thermal,Ni2019Absence} and kagome $\mathrm{YCu_3(OH)_{6.5}Br_{2.5}}$~\cite{Zeng2024Spectral,Hong2022Heat}, see \smref{sec:sm-calorimetry}.

Native XY exchange directly models easy-plane $\mathrm{Co}^{2+}$ and $\mathrm{Yb}^{3+}$ magnets~\cite{Susuki2013Magnetization,Dai2021Spinon,Scheie2024Proximate}, while fourth-order mediator processes, suppressed by $(g/|\Delta|)^2$ relative to the leading exchange, contribute correlated hopping alongside Ising $J^z$ and ring exchange along the square-lattice path and provide additional analog knobs across the frustrated phase diagram, see \smref{sec:sm-pt}.

\begin{acknowledgments}
We thank Ronny Thomale, Titus Neupert, Lev Ioffe, Brayden Ware, Philippe Suchsland, and Nick Shannon for helpful discussions.
\end{acknowledgments}

\section*{Data Availability}
The data supporting the findings of this study are available from the authors upon reasonable request.

\SMmarkmain
\bibliography{refs}

@article{Haegeman2016,
  title = {Unifying time evolution and optimization with matrix product states},
  author = {Haegeman, Jutho and Lubich, Christian and Oseledets, Ivan and Vandereycken, Bart and Verstraete, Frank},
  journal = {Phys. Rev. B},
  volume = {94},
  issue = {16},
  pages = {165116},
  numpages = {15},
  year = {2016},
  month = {Oct},
  publisher = {American Physical Society},
  doi = {10.1103/PhysRevB.94.165116}
}

@article{Bravyi2011Schrieffer,
  title = {Schrieffer--{W}olff transformation for quantum many-body systems},
  author = {Bravyi, Sergey and DiVincenzo, David P. and Loss, Daniel},
  journal = {Ann. Phys.},
  volume = {326},
  number = {10},
  pages = {2793--2826},
  year = {2011},
  month = {Oct},
  publisher = {Elsevier},
  doi = {10.1016/j.aop.2011.06.004}
}

@article{Koch2007Charge,
  title = {Charge-insensitive qubit design derived from the {C}ooper pair box},
  author = {Koch, Jens and Yu, Terri M. and Gambetta, Jay and Houck, A. A. and Schuster, D. I. and Majer, J. and Blais, Alexandre and Devoret, M. H. and Girvin, S. M. and Schoelkopf, R. J.},
  journal = {Phys. Rev. A},
  volume = {76},
  issue = {4},
  pages = {042319},
  numpages = {19},
  year = {2007},
  month = {Oct},
  publisher = {American Physical Society},
  doi = {10.1103/PhysRevA.76.042319}
}

@article{Yan2018Tunable,
  title = {Tunable Coupling Scheme for Implementing High-Fidelity Two-Qubit Gates},
  author = {Yan, Fei and Krantz, Philip and Sung, Youngkyu and Kjaergaard, Morten and Campbell, Daniel L. and Orlando, Terry P. and Gustavsson, Simon and Oliver, William D.},
  journal = {Phys. Rev. Appl.},
  volume = {10},
  issue = {5},
  pages = {054062},
  numpages = {13},
  year = {2018},
  month = {Nov},
  publisher = {American Physical Society},
  doi = {10.1103/PhysRevApplied.10.054062}
}

@article{Sameti2019Floquet,
  title = {Floquet engineering in superconducting circuits: From arbitrary spin-spin interactions to the {K}itaev honeycomb model},
  author = {Sameti, Mahdi and Hartmann, Michael J.},
  journal = {Phys. Rev. A},
  volume = {99},
  issue = {1},
  pages = {012333},
  numpages = {13},
  year = {2019},
  month = {Jan},
  publisher = {American Physical Society},
  doi = {10.1103/PhysRevA.99.012333}
}

@article{Chan2023Plaquette,
  title = {Plaquette valence bond state in the spin-$\frac{1}{2}$ {$J_1$--$J_2$} {XY} model on the square lattice},
  author = {Chan, Y.-H. and Jiang, Hong-Chen and Chen, Y.-C.},
  journal = {Phys. Rev. B},
  volume = {107},
  number = {21},
  pages = {214402},
  year = {2023},
  month = {Jun},
  doi = {10.1103/PhysRevB.107.214402}
}

@misc{MPSKit,
  author       = {Devos, Lukas and Van Damme, Maarten and Haegeman, Jutho},
  title        = {{MPSKit.jl}},
  howpublished = {Zenodo, version 0.14.0},
  year         = {2026},
  doi          = {10.5281/zenodo.10654900},
  url          = {https://github.com/QuantumKitHub/MPSKit.jl}
}

@article{Gong2014Plaquette,
  title = {Plaquette Ordered Phase and Quantum Phase Diagram in the Spin-$\frac{1}{2}$ {${J}_{1}\text{\ensuremath{-}}{J}_{2}$} Square {H}eisenberg Model},
  author = {Gong, Shou-Shu and Zhu, Wei and Sheng, D. N. and Motrunich, Olexei I. and Fisher, Matthew P. A.},
  journal = {Phys. Rev. Lett.},
  volume = {113},
  issue = {2},
  pages = {027201},
  year = {2014},
  month = {Jul},
  publisher = {American Physical Society},
  doi = {10.1103/PhysRevLett.113.027201}
}

@article{Google2025Quantum,
  title = {Quantum error correction below the surface code threshold},
  author = {{Google Quantum AI and Collaborators}},
  journal = {Nature},
  volume = {638},
  number = {8052},
  pages = {920--926},
  year = {2025},
  month = {Feb},
  doi = {10.1038/s41586-024-08449-y}
}

@article{Andersen2025Thermalization,
  title = {Thermalization and criticality on an analogue--digital quantum simulator},
  author = {Andersen, Trond I. and others},
  journal = {Nature},
  volume = {638},
  number = {8049},
  pages = {79--85},
  year = {2025},
  month = {Feb},
  publisher = {Nature Publishing Group},
  doi = {10.1038/s41586-024-08460-3}
}

@article{Struck2011Quantum,
  title={Quantum simulation of frustrated classical magnetism in triangular optical lattices},
  author={Struck, Julian and {\"O}lschl{\"a}ger, Christoph and Le Targat, R and Soltan-Panahi, P and Eckardt, Andr{\'e} and Lewenstein, Maciej and Windpassinger, Patrick and Sengstock, Klaus},
  journal={Science},
  volume={333},
  number={6045},
  pages={996--999},
  year={2011},
  month={Aug},
  publisher={American Association for the Advancement of Science},
  doi={10.1126/science.1207239}
}

@article{Albash2018Adiabatic,
  title={Adiabatic quantum computation},
  author={Albash, Tameem and Lidar, Daniel A.},
  journal={Rev. Mod. Phys.},
  volume={90},
  issue={1},
  pages={015002},
  year={2018},
  month={Jan},
  publisher={American Physical Society},
  doi={10.1103/RevModPhys.90.015002}
}

@article{Knap2013Probing,
  title = {Probing Real-Space and Time-Resolved Correlation Functions with Many-Body {R}amsey Interferometry},
  author = {Knap, Michael and Kantian, Adrian and Giamarchi, Thierry and Bloch, Immanuel and Lukin, Mikhail D. and Demler, Eugene},
  journal = {Phys. Rev. Lett.},
  volume = {111},
  issue = {14},
  pages = {147205},
  numpages = {6},
  year = {2013},
  month = {Oct},
  publisher = {American Physical Society},
  doi = {10.1103/PhysRevLett.111.147205}
}

@article{Muller1981Quantum,
  title = {Quantum spin dynamics of the antiferromagnetic linear chain in zero and nonzero magnetic field},
  author = {M{\"u}ller, Gerhard and Thomas, Harry and Beck, Hans and Bonner, Jill C.},
  journal = {Phys. Rev. B},
  volume = {24},
  number = {3},
  pages = {1429},
  year = {1981},
  month = {Aug},
  doi = {10.1103/PhysRevB.24.1429}
}

@article{Browaeys2020Many,
  title = {Many-body physics with individually controlled {R}ydberg atoms},
  author = {Browaeys, Antoine and Lahaye, Thierry},
  journal = {Nat. Phys.},
  volume = {16},
  number = {2},
  pages = {132--142},
  year = {2020},
  month = {Feb},
  publisher = {Nature Publishing Group UK London},
  doi = {10.1038/s41567-019-0733-z}
}

@article{Feuerpfeil2026Deconfined,
  title = {Unifying {D}irac spin liquids on square and {S}hastry--{S}utherland lattices via fermionic deconfined criticality},
  author = {Feuerpfeil, Andreas and Shackleton, Leyna and Maity, Atanu and Thomale, Ronny and Sachdev, Subir and Iqbal, Yasir},
  journal = {SciPost Phys.},
  volume = {21},
  number = {5},
  pages = {111},
  year = {2026},
  month = {Nov},
  publisher = {Stichting SciPost},
  doi = {10.21468/SciPostPhys.21.5.111}
}

@article{Feuerpfeil2026Higgs,
  title = {Higgs criticality of {D}irac spin liquids on depleted triangular lattices},
  author = {Feuerpfeil, Andreas and Maity, Atanu and Thomale, Ronny and Iqbal, Yasir and Sachdev, Subir},
  journal = {Phys. Rev. B},
  volume = {114},
  issue = {9},
  pages = {094411},
  numpages = {16},
  year = {2026},
  month = {Aug},
  publisher = {American Physical Society},
  doi = {10.1103/nm1n-y5np}
}

@article{Jahromi2020Breathing,
  title = {Spin-$\frac{1}{2}$ kagome {Heisenberg} antiferromagnet with strong breathing anisotropy},
  author = {Jahromi, Saeed and Orus, Roman and Poilblanc, Didier and Mila, Fr{\'e}d{\'e}ric},
  journal = {SciPost Phys.},
  volume = {9},
  number = {6},
  pages = {092},
  year = {2020},
  month = {Dec},
  publisher = {SciPost},
  doi = {10.21468/SciPostPhys.9.6.092},
  url = {https://scipost.org/10.21468/SciPostPhys.9.6.092}
}

@article{Jiang2012Gapped,
  title = {Identifying topological order by entanglement entropy},
  author = {Jiang, Hong-Chen and Wang, Zhenghan and Balents, Leon},
  journal = {Nat. Phys.},
  volume = {8},
  number = {12},
  pages = {902--905},
  year = {2012},
  month = {Dec},
  publisher = {Nature Publishing Group},
  doi = {10.1038/nphys2465},
  issn = {1745-2481}
}

@article{Iqbal2013Gapless,
  title = {Gapless spin-liquid phase in the kagome spin-$\frac{1}{2}$ {Heisenberg} antiferromagnet},
  author = {Iqbal, Yasir and Becca, Federico and Sorella, Sandro and Poilblanc, Didier},
  journal = {Phys. Rev. B},
  volume = {87},
  issue = {6},
  pages = {060405},
  numpages = {5},
  year = {2013},
  month = {Feb},
  publisher = {American Physical Society},
  doi = {10.1103/PhysRevB.87.060405}
}

@article{Yan2011Spin,
  title = {Spin-Liquid Ground State of the {$S = 1/2$} {Kagome} {H}eisenberg Antiferromagnet},
  author = {Yan, Simeng and Huse, David A. and White, Steven R.},
  journal = {Science},
  volume = {332},
  issue = {6034},
  pages = {1173--1176},
  year = {2011},
  month = {Jun},
  publisher = {American Association for the Advancement of Science},
  doi = {10.1126/science.1201080}
}

@article{Depenbrock2012Nature,
  title = {Nature of the Spin-Liquid Ground State of the {$S=1/2$} {H}eisenberg Model on the {Kagome} Lattice},
  author = {Depenbrock, Stefan and McCulloch, Ian P. and Schollw\"ock, Ulrich},
  journal = {Phys. Rev. Lett.},
  volume = {109},
  issue = {6},
  pages = {067201},
  year = {2012},
  month = {Aug},
  publisher = {American Physical Society},
  doi = {10.1103/PhysRevLett.109.067201}
}

@article{He2017Signatures,
  title = {Signatures of {D}irac Cones in a {DMRG} Study of the {Kagome} {H}eisenberg Model},
  author = {He, Yin-Chen and Zaletel, Michael P. and Oshikawa, Masaki and Pollmann, Frank},
  journal = {Phys. Rev. X},
  volume = {7},
  issue = {3},
  pages = {031020},
  year = {2017},
  month = {Jul},
  publisher = {American Physical Society},
  doi = {10.1103/PhysRevX.7.031020}
}

@article{Ferrari2019Dynamical,
  title = {Dynamical Structure Factor of the {${J}_{1}\text{\ensuremath{-}}{J}_{2}$} {H}eisenberg Model on the Triangular Lattice: Magnons, Spinons, and Gauge Fields},
  author = {Ferrari, Francesco and Becca, Federico},
  journal = {Phys. Rev. X},
  volume = {9},
  issue = {3},
  pages = {031026},
  year = {2019},
  month = {Aug},
  publisher = {American Physical Society},
  doi = {10.1103/PhysRevX.9.031026}
}

@article{Roushan2017Chiral,
  title = {Chiral ground-state currents of interacting photons in a synthetic magnetic field},
  author = {Roushan, Pedram and Neill, Charles and Megrant, Anthony and Chen, Yu and Babbush, Ryan and Barends, Rami and Campbell, Brooks and Chen, Zijun and Chiaro, Ben and Dunsworth, Andrew and Fowler, A. and Jeffrey, E. and Kelly, J. and Lucero, E. and Mutus, J. and O'Malley, P. J. J. and Neeley, M. and Quintana, C. and Sank, D. and Vainsencher, A. and Wenner, J. and White, T. and Kapit, E. and Neven, H. and Martinis, J.},
  journal = {Nat. Phys.},
  volume = {13},
  number = {2},
  pages = {146--151},
  year = {2017},
  month = {Feb},
  publisher = {Nature Publishing Group UK London},
  doi = {10.1038/nphys3930}
}

@article{Norman2016Colloquium,
  title = {Colloquium: Herbertsmithite and the search for the quantum spin liquid},
  author = {Norman, M. R.},
  journal = {Rev. Mod. Phys.},
  volume = {88},
  number = {4},
  pages = {041002},
  year = {2016},
  month = {Dec},
  publisher = {APS},
  doi = {10.1103/RevModPhys.88.041002}
}

@article{Balents2010Spin,
  title={Spin liquids in frustrated magnets},
  author={Balents, Leon},
  journal={Nature},
  volume={464},
  number={7286},
  pages={199--208},
  year={2010},
  month={Mar},
  publisher={Nature Publishing Group},
  doi={10.1038/nature08917}
}

@article{Troyer2005Computational,
  title = {Computational complexity and fundamental limitations to fermionic quantum {M}onte {C}arlo simulations},
  author = {Troyer, Matthias and Wiese, Uwe-Jens},
  journal = {Phys. Rev. Lett.},
  volume = {94},
  number = {17},
  pages = {170201},
  year = {2005},
  month = {May},
  publisher = {APS},
  doi = {10.1103/PhysRevLett.94.170201}
}

@misc{andersen2026precisionquantumsimulationmagnon,
      title={Precision quantum simulation of magnon spectra and interactions}, 
      author={Andersen, Trond I. and others},
      year={2026},
      eprint={2607.13301},
      archivePrefix={arXiv},
      primaryClass={quant-ph},
      url={https://arxiv.org/abs/2607.13301}, 
}

@article{He2015Distinct,
  title = {Distinct Spin Liquids and Their Transitions in Spin-$1/2$ {$XXZ$} {Kagome} Antiferromagnets},
  author = {He, Yin-Chen and Chen, Yan},
  journal = {Phys. Rev. Lett.},
  volume = {114},
  issue = {3},
  pages = {037201},
  year = {2015},
  month = {Jan},
  publisher = {American Physical Society},
  doi = {10.1103/PhysRevLett.114.037201}
}

@article{Hu2015Variational,
  title = {Variational {M}onte {C}arlo study of a gapless spin liquid in the spin-$\frac{1}{2}$ {$XXZ$} antiferromagnetic model on the kagome lattice},
  author = {Hu, Wen-Jun and Gong, Shou-Shu and Becca, Federico and Sheng, D. N.},
  journal = {Phys. Rev. B},
  volume = {92},
  number = {20},
  pages = {201105},
  year = {2015},
  month = {Nov},
  doi = {10.1103/PhysRevB.92.201105}
}

@article{Ran2007Projected,
  title = {Projected-Wave-Function Study of the Spin-$1/2$ {H}eisenberg Model on the Kagom{\'e} Lattice},
  author = {Ran, Ying and Hermele, Michael and Lee, Patrick A. and Wen, Xiao-Gang},
  journal = {Phys. Rev. Lett.},
  volume = {98},
  number = {11},
  pages = {117205},
  year = {2007},
  month = {Mar},
  doi = {10.1103/PhysRevLett.98.117205}
}

@article{Hermele2008Properties,
  title = {Properties of an algebraic spin liquid on the kagome lattice},
  author = {Hermele, Michael and Ran, Ying and Lee, Patrick A. and Wen, Xiao-Gang},
  journal = {Phys. Rev. B},
  volume = {77},
  number = {22},
  pages = {224413},
  year = {2008},
  month = {Jun},
  doi = {10.1103/PhysRevB.77.224413}
}

@misc{Bornet2026Dirac,
  title = {Dirac Spin Liquid Candidate in a {R}ydberg Quantum Simulator},
  author = {Bornet, Guillaume and Bintz, Marcus and Chen, Cheng and Emperauger, Gabriel and Qiao, Mu and Martin, Romain and Barredo, Daniel and Chatterjee, Shubhayu and Liu, Vincent S. and Lahaye, Thierry and Zaletel, Michael P. and Yao, Norman Y. and Browaeys, Antoine},
  year = {2026},
  eprint = {2602.14323},
  archivePrefix = {arXiv},
  primaryClass = {cond-mat.quant-gas},
  url = {https://arxiv.org/abs/2602.14323}
}

@article{Fitzner2026Thermometry,
  title = {Thermometry for a kagome lattice dipolar {R}ydberg simulator},
  author = {Fitzner, Erik and Lesanovsky, Igor and Sbierski, Bj{\"o}rn},
  journal = {Phys. Rev. B},
  volume = {114},
  number = {17},
  pages = {L171112},
  year = {2026},
  month = {Sep},
  doi = {10.1103/znkq-plhz}
}

@article{Zhitomirsky2005Effective,
  title = {Effective quantum dimer model for trimerized kagom{\'e} antiferromagnet},
  author = {Zhitomirsky, M. E.},
  journal = {Phys. Rev. B},
  volume = {71},
  number = {21},
  pages = {214413},
  year = {2005},
  month = {Jun},
  doi = {10.1103/PhysRevB.71.214413}
}

@article{Repellin2017Stability,
  title = {Stability of the spin-$\frac{1}{2}$ kagome ground state with breathing anisotropy},
  author = {Repellin, C{\'e}cile and He, Yin-Chen and Pollmann, Frank},
  journal = {Phys. Rev. B},
  volume = {96},
  number = {20},
  pages = {205124},
  year = {2017},
  month = {Nov},
  doi = {10.1103/PhysRevB.96.205124}
}

@article{Han2012Fractionalized,
  title = {Fractionalized excitations in the spin-liquid state of a kagome-lattice antiferromagnet},
  author = {Han, Tian-Heng and Helton, Joel S. and Chu, Shaoyan and Nocera, Daniel G. and Rodriguez-Rivera, Jose A. and Broholm, Collin and Lee, Young S.},
  journal = {Nature},
  volume = {492},
  number = {7429},
  pages = {406--410},
  year = {2012},
  month = {Dec},
  doi = {10.1038/nature11659}
}

@article{Coldea2003Extended,
  title = {Extended scattering continua characteristic of spin fractionalization in the two-dimensional frustrated quantum magnet {Cs}$_2${CuCl}$_4$ observed by neutron scattering},
  author = {Coldea, R. and Tennant, D. A. and Tylczynski, Z.},
  journal = {Phys. Rev. B},
  volume = {68},
  number = {13},
  pages = {134424},
  year = {2003},
  month = {Oct},
  doi = {10.1103/PhysRevB.68.134424}
}

@article{Kohno2007Spinons,
  title = {Spinons and triplons in spatially anisotropic frustrated antiferromagnets},
  author = {Kohno, Masanori and Starykh, Oleg A. and Balents, Leon},
  journal = {Nat. Phys.},
  volume = {3},
  number = {11},
  pages = {790--795},
  year = {2007},
  month = {Nov},
  doi = {10.1038/nphys749}
}

@article{Starykh2007Ordering,
  title = {Ordering in Spatially Anisotropic Triangular Antiferromagnets},
  author = {Starykh, Oleg A. and Balents, Leon},
  journal = {Phys. Rev. Lett.},
  volume = {98},
  number = {7},
  pages = {077205},
  year = {2007},
  month = {Feb},
  doi = {10.1103/PhysRevLett.98.077205}
}

@article{Zheng2006Anomalous,
  title = {Anomalous Excitation Spectra of Frustrated Quantum Antiferromagnets},
  author = {Zheng, Weihong and Fj{\ae}restad, John O. and Singh, Rajiv R. P. and McKenzie, Ross H. and Coldea, Radu},
  journal = {Phys. Rev. Lett.},
  volume = {96},
  number = {5},
  pages = {057201},
  year = {2006},
  month = {Feb},
  doi = {10.1103/PhysRevLett.96.057201}
}

@article{Orain2017Nature,
  title = {Nature of the Spin Liquid Ground State in a Breathing {Kagome} Compound Studied by {NMR} and Series Expansion},
  author = {Orain, J.-C. and Bernu, B. and Mendels, P. and Clark, L. and Aidoudi, F. H. and Lightfoot, P. and Morris, R. E. and Bert, F.},
  journal = {Phys. Rev. Lett.},
  volume = {118},
  number = {23},
  pages = {237203},
  year = {2017},
  month = {Jun},
  doi = {10.1103/PhysRevLett.118.237203}
}

@article{Yamashita2010Highly,
  title = {Highly Mobile Gapless Excitations in a Two-Dimensional Candidate Quantum Spin Liquid},
  author = {Yamashita, Minoru and Nakata, Norihito and Senshu, Yoshinori and Nagata, Masaki and Yamamoto, Hiroshi M. and Kato, Reizo and Shibauchi, Takasada and Matsuda, Yuji},
  journal = {Science},
  volume = {328},
  number = {5983},
  pages = {1246--1248},
  year = {2010},
  month = {Jun},
  doi = {10.1126/science.1188200}
}

@article{Ni2019Absence,
  title = {Absence of Magnetic Thermal Conductivity in the Quantum Spin Liquid Candidate {EtMe}$_3${Sb}[{Pd}(dmit)$_2$]$_2$},
  author = {Ni, J. M. and Pan, B. L. and Song, B. Q. and Huang, Y. Y. and Zeng, J. Y. and Yu, Y. J. and Cheng, E. J. and Wang, L. S. and Dai, D. Z. and Kato, R. and Li, S. Y.},
  journal = {Phys. Rev. Lett.},
  volume = {123},
  number = {24},
  pages = {247204},
  year = {2019},
  month = {Dec},
  doi = {10.1103/PhysRevLett.123.247204}
}

@article{Karrasch2012Finite,
  title = {Finite-Temperature Dynamical Density Matrix Renormalization Group and the {D}rude Weight of Spin-$1/2$ Chains},
  author = {Karrasch, C. and Bardarson, J. H. and Moore, J. E.},
  journal = {Phys. Rev. Lett.},
  volume = {108},
  number = {22},
  pages = {227206},
  year = {2012},
  month = {May},
  doi = {10.1103/PhysRevLett.108.227206}
}

@article{Ran2009Spontaneous,
  title = {Spontaneous Spin Ordering of a {D}irac Spin Liquid in a Magnetic Field},
  author = {Ran, Ying and Ko, Wing-Ho and Lee, Patrick A. and Wen, Xiao-Gang},
  journal = {Phys. Rev. Lett.},
  volume = {102},
  number = {4},
  pages = {047205},
  year = {2009},
  month = {Jan},
  doi = {10.1103/PhysRevLett.102.047205}
}

@article{Chernyshev2009Spin,
  title = {Spin waves in a triangular lattice antiferromagnet: Decays, spectrum renormalization, and singularities},
  author = {Chernyshev, A. L. and Zhitomirsky, M. E.},
  journal = {Phys. Rev. B},
  volume = {79},
  number = {14},
  pages = {144416},
  year = {2009},
  month = {Apr},
  note = {Erratum: Phys. Rev. B \textbf{91}, 219905(E) (2015)},
  doi = {10.1103/PhysRevB.79.144416}
}

@article{Ghioldi2015Magnons,
  title = {Magnons and excitation continuum in {$XXZ$} triangular antiferromagnetic model: Application to {$\mathrm{Ba}_3\mathrm{CoSb}_2\mathrm{O}_9$}},
  author = {Ghioldi, E. A. and Mezio, A. and Manuel, L. O. and Singh, R. R. P. and Oitmaa, J. and Trumper, A. E.},
  journal = {Phys. Rev. B},
  volume = {91},
  number = {13},
  pages = {134423},
  year = {2015},
  month = {Apr},
  doi = {10.1103/PhysRevB.91.134423}
}

@article{Scheie2024Proximate,
  title = {Proximate spin liquid and fractionalization in the triangular antiferromagnet {KYbSe}$_2$},
  author = {Scheie, A. O. and Ghioldi, E. A. and Xing, J. and Paddison, J. A. M. and Sherman, N. E. and Dupont, M. and Sanjeewa, L. D. and Lee, Sangyun and Woods, A. J. and Abernathy, D. and Pajerowski, D. M. and Williams, T. J. and Zhang, Shang-Shun and Manuel, L. O. and Trumper, A. E. and Pemmaraju, C. D. and Sefat, A. S. and Parker, D. S. and Devereaux, T. P. and Movshovich, R. and Moore, J. E. and Batista, C. D. and Tennant, D. A.},
  journal = {Nat. Phys.},
  volume = {20},
  number = {1},
  pages = {74--81},
  year = {2024},
  month = {Jan},
  publisher = {Nature Publishing Group},
  doi = {10.1038/s41567-023-02259-1}
}

@article{Senthil2004Deconfined,
  title = {Deconfined Quantum Critical Points},
  author = {Senthil, T. and Vishwanath, Ashvin and Balents, Leon and Sachdev, Subir and Fisher, Matthew P. A.},
  journal = {Science},
  volume = {303},
  number = {5663},
  pages = {1490--1494},
  year = {2004},
  month = {Mar},
  publisher = {American Association for the Advancement of Science},
  doi = {10.1126/science.1091806}
}

@article{Shao2017Nearly,
  title = {Nearly Deconfined Spinon Excitations in the Square-Lattice Spin-$1/2$ {H}eisenberg Antiferromagnet},
  author = {Shao, Hui and Qin, Yan Qi and Capponi, Sylvain and Chesi, Stefano and Meng, Zi Yang and Sandvik, Anders W.},
  journal = {Phys. Rev. X},
  volume = {7},
  number = {4},
  pages = {041072},
  year = {2017},
  month = {Dec},
  publisher = {American Physical Society},
  doi = {10.1103/PhysRevX.7.041072}
}

@article{Susuki2013Magnetization,
  title = {Magnetization Process and Collective Excitations in the {$S=1/2$} Triangular-Lattice {H}eisenberg Antiferromagnet {$\mathrm{Ba_3CoSb_2O_9}$}},
  author = {Susuki, Takuya and Kurita, Nobuyuki and Tanaka, Takuya and Nojiri, Hiroyuki and Matsuo, Akira and Kindo, Koichi and Tanaka, Hidekazu},
  journal = {Phys. Rev. Lett.},
  volume = {110},
  number = {26},
  pages = {267201},
  year = {2013},
  month = {Jun},
  doi = {10.1103/PhysRevLett.110.267201}
}

@article{Hong2022Heat,
  title = {Heat transport of the kagome {H}eisenberg quantum spin liquid candidate {$\mathrm{YCu_3(OH)_{6.5}Br_{2.5}}$}: Localized magnetic excitations and a putative spin gap},
  author = {Hong, Xiaochen and Behnami, Mahdi and Yuan, Long and Li, Boqiang and Brenig, Wolfram and B{\"u}chner, Bernd and Li, Yuesheng and Hess, Christian},
  journal = {Phys. Rev. B},
  volume = {106},
  number = {22},
  pages = {L220406},
  year = {2022},
  month = {Dec},
  doi = {10.1103/PhysRevB.106.L220406}
}

@article{Sheckelton2012Possible,
  title = {Possible valence-bond condensation in the frustrated cluster magnet {$\mathrm{LiZn_2Mo_3O_8}$}},
  author = {Sheckelton, J. P. and Neilson, J. R. and Soltan, D. G. and McQueen, T. M.},
  journal = {Nat. Mater.},
  volume = {11},
  number = {6},
  pages = {493--496},
  year = {2012},
  month = {May},
  doi = {10.1038/nmat3329}
}

@article{Hofmann2001Strong,
  title = {Strong Damping of Phononic Heat Current by Magnetic Excitations in {SrCu$_2$(BO$_3$)$_2$}},
  author = {Hofmann, M. and Lorenz, T. and Uhrig, G. S. and Kierspel, H. and Zabara, O. and Freimuth, A. and Kageyama, H. and Ueda, Y.},
  journal = {Phys. Rev. Lett.},
  volume = {87},
  number = {4},
  pages = {047202},
  year = {2001},
  month = {Jul},
  publisher = {American Physical Society},
  doi = {10.1103/PhysRevLett.87.047202}
}

@article{Roland2002Quantum,
  title = {Quantum search by local adiabatic evolution},
  author = {Roland, J{\'e}r{\'e}mie and Cerf, Nicolas J.},
  journal = {Phys. Rev. A},
  volume = {65},
  number = {4},
  pages = {042308},
  year = {2002},
  month = {Mar},
  publisher = {American Physical Society},
  doi = {10.1103/PhysRevA.65.042308}
}

@article{Gu2009Fidelity,
  title = {Fidelity susceptibility and quantum adiabatic condition in thermodynamic limits},
  author = {Gu, Shi-Jian},
  journal = {Phys. Rev. E},
  volume = {79},
  number = {6},
  pages = {061125},
  year = {2009},
  month = {Jun},
  publisher = {American Physical Society},
  doi = {10.1103/PhysRevE.79.061125}
}

@article{Kim2024Variational,
  title = {Variational Adiabatic Transport of Tensor Networks},
  author = {Kim, Hyeongjin and Fishman, Matthew and Sels, Dries},
  journal = {PRX Quantum},
  volume = {5},
  number = {2},
  pages = {020361},
  year = {2024},
  month = {Jun},
  publisher = {American Physical Society},
  doi = {10.1103/PRXQuantum.5.020361}
}

@article{Zhitomirsky1996Valence,
  title = {Valence-bond crystal phase of a frustrated spin-$1/2$ square-lattice antiferromagnet},
  author = {Zhitomirsky, M. E. and Ueda, Kazuo},
  journal = {Phys. Rev. B},
  volume = {54},
  number = {13},
  pages = {9007--9010},
  year = {1996},
  month = {Oct},
  publisher = {American Physical Society},
  doi = {10.1103/PhysRevB.54.9007}
}

@article{Rosen2024Synthetic,
  title = {A synthetic magnetic vector potential in a {2D} superconducting qubit array},
  author = {Rosen, Ilan T. and Muschinske, Sarah and Barrett, Cora N. and Chatterjee, Arkya and Hays, Max and DeMarco, Michael A. and Karamlou, Amir H. and Rower, David A. and Das, Rabindra and Kim, David K. and Niedzielski, Bethany M. and Schuldt, Meghan and Serniak, Kyle and Schwartz, Mollie E. and Yoder, Jonilyn L. and Grover, Jeffrey A. and Oliver, William D.},
  journal = {Nat. Phys.},
  volume = {20},
  number = {12},
  pages = {1881--1887},
  year = {2024},
  month = {Dec},
  doi = {10.1038/s41567-024-02661-3}
}

@article{Chen2018Exponential,
  title = {Exponential Thermal Tensor Network Approach for Quantum Lattice Models},
  author = {Chen, Bin-Bin and Chen, Lei and Chen, Ziyu and Li, Wei and Weichselbaum, Andreas},
  journal = {Phys. Rev. X},
  volume = {8},
  number = {3},
  pages = {031082},
  year = {2018},
  month = {Sep},
  doi = {10.1103/PhysRevX.8.031082}
}

@article{Burkard2026Dynamic,
  title = {Dynamic Correlations of Frustrated Quantum Spins from High-Temperature Expansion},
  author = {Burkard, Ruben and Schneider, Benedikt and Sbierski, Bj{\"o}rn},
  journal = {Phys. Rev. Lett.},
  volume = {136},
  number = {5},
  pages = {056501},
  year = {2026},
  month = {Feb},
  doi = {10.1103/jtjk-x2lw}
}

@article{Begusic2025Real,
  title = {Real-Time Operator Evolution in Two and Three Dimensions via Sparse {P}auli Dynamics},
  author = {Begu{\v{s}}i{\'c}, Tomislav and Chan, Garnet Kin-Lic},
  journal = {PRX Quantum},
  volume = {6},
  number = {2},
  pages = {020302},
  year = {2025},
  month = {Apr},
  doi = {10.1103/PRXQuantum.6.020302}
}

@article{OBrien2026Circuit,
  title = {Circuit-{QED} Lattice System with Flexible Connectivity and Gapped Flat Bands for Photon-Mediated Spin Models},
  author = {O'Brien, Kellen and Amouzegar, Maya and Lee, Won Chan and Ritter, Martin and Koll{\'a}r, Alicia J.},
  journal = {PRX Quantum},
  volume = {7},
  number = {1},
  pages = {010321},
  year = {2026},
  month = {Jan},
  doi = {10.1103/z9n2-mmmf}
}

@article{Kovalska2026Tangent,
  title = {Tangent-space {K}rylov computation of real-frequency spectral functions: Influence of density-assisted hopping on {2D} {M}ott physics},
  author = {Kovalska, Oleksandra and von Delft, Jan and Gleis, Andreas},
  journal = {Phys. Rev. Lett.},
  volume = {137},
  number = {17},
  pages = {176503},
  year = {2026},
  month = {Oct},
  doi = {10.1103/6f9c-gb69}
}

@article{Li2024Time,
  title = {Time-dependent variational principle with controlled bond expansion for matrix product states},
  author = {Li, Jheng-Wei and Gleis, Andreas and von Delft, Jan},
  journal = {Phys. Rev. Lett.},
  volume = {133},
  number = {2},
  pages = {026401},
  year = {2024},
  month = {Jul},
  doi = {10.1103/PhysRevLett.133.026401}
}

@article{Jaklic1994Lanczos,
  title = {{L}anczos method for the calculation of finite-temperature quantities in correlated systems},
  author = {Jakli{\v{c}}, J. and Prelov{\v{s}}ek, P.},
  journal = {Phys. Rev. B},
  volume = {49},
  number = {7},
  pages = {5065--5068},
  year = {1994},
  month = {Feb},
  doi = {10.1103/PhysRevB.49.5065}
}

@article{Sugiura2012Thermal,
  title = {Thermal pure quantum states at finite temperature},
  author = {Sugiura, Sho and Shimizu, Akira},
  journal = {Phys. Rev. Lett.},
  volume = {108},
  number = {24},
  pages = {240401},
  year = {2012},
  month = {Jun},
  doi = {10.1103/PhysRevLett.108.240401}
}

@article{Savary2016Quantum,
  title = {Quantum spin liquids: a review},
  author = {Savary, Lucile and Balents, Leon},
  journal = {Rep. Prog. Phys.},
  volume = {80},
  number = {1},
  pages = {016502},
  year = {2017},
  month = {Jan},
  publisher = {IOP Publishing},
  doi = {10.1088/0034-4885/80/1/016502}
}

@article{Broholm2020Quantum,
  title = {Quantum spin liquids},
  author = {Broholm, C. and Cava, R. J. and Kivelson, S. A. and Nocera, D. G. and Norman, M. R. and Senthil, T.},
  journal = {Science},
  volume = {367},
  number = {6475},
  pages = {eaay0668},
  year = {2020},
  month = {Jan},
  publisher = {American Association for the Advancement of Science},
  doi = {10.1126/science.aay0668}
}

@article{Zeng2024Spectral,
  title = {Spectral evidence for {D}irac spinons in a kagome lattice antiferromagnet},
  author = {Zeng, Zhenyuan and Zhou, Chengkang and Zhou, Honglin and Han, Lankun and Chi, Runze and Li, Kuo and Kofu, Maiko and Nakajima, Kenji and Wei, Yuan and Zhang, Wenliang and Mazzone, Daniel G. and Meng, Zi Yang and Li, Shiliang},
  journal = {Nat. Phys.},
  volume = {20},
  number = {7},
  pages = {1097--1102},
  year = {2024},
  month = {May},
  doi = {10.1038/s41567-024-02495-z}
}

@misc{Bintz2024Dirac,
  title = {Dirac spin liquid in quantum dipole arrays},
  author = {Bintz, Marcus and Liu, Vincent S. and Hauschild, Johannes and Khalifa, Ahmed and Chatterjee, Shubhayu and Zaletel, Michael P. and Yao, Norman Y.},
  year = {2024},
  eprint = {2406.00098},
  archivePrefix = {arXiv},
  primaryClass = {cond-mat.str-el},
  url = {https://arxiv.org/abs/2406.00098}
}

@article{Liao2017Gapless,
  title = {Gapless Spin-Liquid Ground State in the {$S=1/2$} {K}agome Antiferromagnet},
  author = {Liao, H. J. and Xie, Z. Y. and Chen, J. and Liu, Z. Y. and Xie, H. D. and Huang, R. Z. and Normand, B. and Xiang, T.},
  journal = {Phys. Rev. Lett.},
  volume = {118},
  number = {13},
  pages = {137202},
  year = {2017},
  month = {Mar},
  publisher = {American Physical Society},
  doi = {10.1103/PhysRevLett.118.137202}
}

@article{Lauchli2019S,
  title = {{$S=\frac{1}{2}$} kagome {H}eisenberg antiferromagnet revisited},
  author = {L{\"a}uchli, Andreas M. and Sudan, Julien and Moessner, Roderich},
  journal = {Phys. Rev. B},
  volume = {100},
  number = {15},
  pages = {155142},
  year = {2019},
  month = {Oct},
  doi = {10.1103/PhysRevB.100.155142}
}

@article{Zhu2019Identifying,
  title = {Identifying spinon excitations from dynamic structure factor of spin-1/2 {H}eisenberg antiferromagnet on the {K}agome lattice},
  author = {Zhu, W. and Gong, Shou-Shu and Sheng, D. N.},
  journal = {Proc. Natl. Acad. Sci. U.S.A.},
  volume = {116},
  number = {12},
  pages = {5437--5441},
  year = {2019},
  month = {Mar},
  doi = {10.1073/pnas.1807840116}
}

@article{Iqbal2018Persistence,
  title = {Persistence of the gapless spin liquid in the breathing kagome {H}eisenberg antiferromagnet},
  author = {Iqbal, Yasir and Poilblanc, Didier and Thomale, Ronny and Becca, Federico},
  journal = {Phys. Rev. B},
  volume = {97},
  number = {11},
  pages = {115127},
  year = {2018},
  month = {Mar},
  doi = {10.1103/PhysRevB.97.115127}
}

@article{Iqbal2020Gapped,
  title = {Gapped {$\mathbb{Z}_2$} spin liquid in the breathing kagome {H}eisenberg antiferromagnet},
  author = {Iqbal, Mohsin and Poilblanc, Didier and Schuch, Norbert},
  journal = {Phys. Rev. B},
  volume = {101},
  number = {15},
  pages = {155141},
  year = {2020},
  month = {Apr},
  doi = {10.1103/PhysRevB.101.155141}
}

@article{Schaffer2017Quantum,
  title = {Quantum spin liquid in a breathing kagome lattice},
  author = {Schaffer, Robert and Huh, Yejin and Hwang, Kyusung and Kim, Yong Baek},
  journal = {Phys. Rev. B},
  volume = {95},
  number = {5},
  pages = {054410},
  year = {2017},
  month = {Feb},
  doi = {10.1103/PhysRevB.95.054410}
}

@article{Nomura2021Dirac,
  title = {Dirac-type nodal spin liquid revealed by refined quantum many-body solver using neural-network wave function, correlation ratio, and level spectroscopy},
  author = {Nomura, Yusuke and Imada, Masatoshi},
  journal = {Phys. Rev. X},
  volume = {11},
  number = {3},
  pages = {031034},
  year = {2021},
  month = {Aug},
  publisher = {American Physical Society},
  doi = {10.1103/PhysRevX.11.031034}
}

@article{Ferrari2020Gapless,
  title = {Gapless spin liquid and valence-bond solid in the {${J}_{1}$--${J}_{2}$} {H}eisenberg model on the square lattice: Insights from singlet and triplet excitations},
  author = {Ferrari, Francesco and Becca, Federico},
  journal = {Phys. Rev. B},
  volume = {102},
  number = {1},
  pages = {014417},
  year = {2020},
  month = {Jul},
  publisher = {American Physical Society},
  doi = {10.1103/PhysRevB.102.014417}
}

@article{Liu2022Gapless,
  title = {Gapless quantum spin liquid and global phase diagram of the spin-1/2 {$J_1$--$J_2$} square antiferromagnetic {H}eisenberg model},
  author = {Liu, Wen-Yuan and Gong, Shou-Shu and Li, Yu-Bin and Poilblanc, Didier and Chen, Wei-Qiang and Gu, Zheng-Cheng},
  journal = {Sci. Bull.},
  volume = {67},
  number = {10},
  pages = {1034--1041},
  year = {2022},
  month = {May},
  publisher = {Elsevier},
  doi = {10.1016/j.scib.2022.03.010}
}

@article{Wang2018Critical,
  title = {Critical Level Crossings and Gapless Spin Liquid in the Square-Lattice Spin-$1/2$ {${J}_{1}$--${J}_{2}$} {H}eisenberg Antiferromagnet},
  author = {Wang, Ling and Sandvik, Anders W.},
  journal = {Phys. Rev. Lett.},
  volume = {121},
  number = {10},
  pages = {107202},
  year = {2018},
  month = {Sep},
  publisher = {American Physical Society},
  doi = {10.1103/PhysRevLett.121.107202}
}

@article{Drescher2023Dynamical,
  title = {Dynamical signatures of symmetry-broken and liquid phases in an {$S=1/2$} {H}eisenberg antiferromagnet on the triangular lattice},
  author = {Drescher, Markus and Vanderstraeten, Laurens and Moessner, Roderich and Pollmann, Frank},
  journal = {Phys. Rev. B},
  volume = {108},
  number = {22},
  pages = {L220401},
  year = {2023},
  month = {Dec},
  doi = {10.1103/PhysRevB.108.L220401}
}

@article{Anderson1973Resonating,
  title = {Resonating valence bonds: A new kind of insulator?},
  author = {Anderson, Philip W.},
  journal = {Mater. Res. Bull.},
  volume = {8},
  number = {2},
  pages = {153--160},
  year = {1973},
  month = {Feb},
  publisher = {Elsevier},
  doi = {10.1016/0025-5408(73)90167-0}
}

@article{Zhou2017Quantum,
  title = {Quantum spin liquid states},
  author = {Zhou, Yi and Kanoda, Kazushi and Ng, Tai-Kai},
  journal = {Rev. Mod. Phys.},
  volume = {89},
  number = {2},
  pages = {025003},
  year = {2017},
  month = {Apr},
  publisher = {APS},
  doi = {10.1103/RevModPhys.89.025003}
}

@article{Smaha2020Materializing,
  title = {Materializing rival ground states in the barlowite family of kagome magnets: quantum spin liquid, spin ordered, and valence bond crystal states},
  author = {Smaha, Rebecca W. and He, Wei and Jiang, Jack Mingde and Wen, Jiajia and Jiang, Yi-Fan and Sheckelton, John P. and Titus, Charles J. and Wang, Suyin Grass and Chen, Yu-Sheng and Teat, Simon J. and Aczel, Adam A. and Zhao, Yang and Xu, Guangyong and Lynn, Jeffrey W. and Jiang, Hong-Chen and Lee, Young S.},
  journal = {npj Quantum Mater.},
  volume = {5},
  number = {1},
  pages = {23},
  year = {2020},
  month = {Apr},
  doi = {10.1038/s41535-020-0222-8}
}

@article{Wang2021Emergence,
  title = {Emergence of spin singlets with inhomogeneous gaps in the kagome lattice {H}eisenberg antiferromagnets {Z}n-barlowite and herbertsmithite},
  author = {Wang, Jiaming and Yuan, Weishi and Singer, Philip M. and Smaha, Rebecca W. and He, Wei and Wen, Jiajia and Lee, Young S. and Imai, Takashi},
  journal = {Nat. Phys.},
  volume = {17},
  number = {10},
  pages = {1109--1113},
  year = {2021},
  month = {Aug},
  doi = {10.1038/s41567-021-01310-3}
}

@article{Clark2013Gapless,
  title = {Gapless Spin Liquid Ground State in the {$S=1/2$} Vanadium Oxyfluoride {K}agome Antiferromagnet [{NH}$_4$]$_2$[{C}$_7${H}$_{14}${N}][{V}$_7${O}$_6${F}$_{18}$]},
  author = {Clark, L. and Orain, J. C. and Bert, F. and De Vries, M. A. and Aidoudi, F. H. and Morris, R. E. and Lightfoot, P. and Lord, J. S. and Telling, M. T. F. and Bonville, P. and Attfield, J. P. and Mendels, P. and Harrison, A.},
  journal = {Phys. Rev. Lett.},
  volume = {110},
  number = {20},
  pages = {207208},
  year = {2013},
  month = {May},
  doi = {10.1103/PhysRevLett.110.207208}
}

@article{Tang2013Confinement,
  title = {Confinement and Deconfinement of Spinons in Two Dimensions},
  author = {Tang, Ying and Sandvik, Anders W.},
  journal = {Phys. Rev. Lett.},
  volume = {110},
  number = {21},
  pages = {217213},
  year = {2013},
  month = {May},
  publisher = {American Physical Society},
  doi = {10.1103/PhysRevLett.110.217213}
}

@article{Hu2013Direct,
  title = {Direct evidence for a gapless {${Z}_{2}$} spin liquid by frustrating {N\'eel} antiferromagnetism},
  author = {Hu, Wen-Jun and Becca, Federico and Parola, Alberto and Sorella, Sandro},
  journal = {Phys. Rev. B},
  volume = {88},
  number = {6},
  pages = {060402},
  year = {2013},
  month = {Aug},
  publisher = {American Physical Society},
  doi = {10.1103/PhysRevB.88.060402}
}

@article{Ferrari2018Spectral,
  title = {Spectral signatures of fractionalization in the frustrated {H}eisenberg model on the square lattice},
  author = {Ferrari, Francesco and Becca, Federico},
  journal = {Phys. Rev. B},
  volume = {98},
  number = {10},
  pages = {100405},
  year = {2018},
  month = {Sep},
  publisher = {American Physical Society},
  doi = {10.1103/PhysRevB.98.100405}
}

@article{Doretto2014Plaquette,
  title = {Plaquette valence-bond solid in the square-lattice {$J_1$--$J_2$} antiferromagnet {H}eisenberg model: A bond operator approach},
  author = {Doretto, R. L.},
  journal = {Phys. Rev. B},
  volume = {89},
  number = {10},
  pages = {104415},
  year = {2014},
  month = {Mar},
  publisher = {American Physical Society},
  doi = {10.1103/PhysRevB.89.104415}
}

@article{Yunoki2006Two,
  title = {Two spin liquid phases in the spatially anisotropic triangular {H}eisenberg model},
  author = {Yunoki, Seiji and Sorella, Sandro},
  journal = {Phys. Rev. B},
  volume = {74},
  number = {1},
  pages = {014408},
  year = {2006},
  month = {Jul},
  publisher = {American Physical Society},
  doi = {10.1103/PhysRevB.74.014408}
}

@article{Heidarian2009Spin,
  title = {Spin-$\frac{1}{2}$ {H}eisenberg model on the anisotropic triangular lattice: From magnetism to a one-dimensional spin liquid},
  author = {Heidarian, Dariush and Sorella, Sandro and Becca, Federico},
  journal = {Phys. Rev. B},
  volume = {80},
  number = {1},
  pages = {012404},
  year = {2009},
  month = {Jul},
  publisher = {American Physical Society},
  doi = {10.1103/PhysRevB.80.012404}
}

@article{Jiang2008DMRG,
  title = {Density Matrix Renormalization Group Numerical Study of the {K}agome Antiferromagnet},
  author = {Jiang, H. C. and Weng, Z. Y. and Sheng, D. N.},
  journal = {Phys. Rev. Lett.},
  volume = {101},
  number = {11},
  pages = {117203},
  year = {2008},
  month = {Sep},
  doi = {10.1103/PhysRevLett.101.117203}
}

@article{Singh2007Ground,
  title = {Ground state of the spin-$1/2$ kagome-lattice {H}eisenberg antiferromagnet},
  author = {Singh, Rajiv R. P. and Huse, David A.},
  journal = {Phys. Rev. B},
  volume = {76},
  number = {18},
  pages = {180407},
  year = {2007},
  month = {Nov},
  publisher = {American Physical Society},
  doi = {10.1103/PhysRevB.76.180407}
}

@misc{Lauchli2009Dynamical,
  title = {Dynamical Correlations of the {K}agome {$S=1/2$} {H}eisenberg Quantum Antiferromagnet},
  author = {L{\"a}uchli, Andreas M. and Lhuillier, Claire},
  year = {2009},
  eprint = {0901.1065},
  archivePrefix = {arXiv},
  primaryClass = {cond-mat.str-el},
  url = {https://arxiv.org/abs/0901.1065}
}

@article{Mila1998Low,
  title = {Low-Energy Sector of the {$S=1/2$} {K}agome Antiferromagnet},
  author = {Mila, F.},
  journal = {Phys. Rev. Lett.},
  volume = {81},
  number = {11},
  pages = {2356--2359},
  year = {1998},
  month = {Sep},
  doi = {10.1103/PhysRevLett.81.2356}
}

@article{Casper2021Breathing,
  title = {Breathing kagome {XY} quantum magnet with four-site ring exchange},
  author = {Casper, N. and Brenig, W.},
  journal = {Phys. Rev. B},
  volume = {103},
  number = {9},
  pages = {094434},
  year = {2021},
  month = {Mar},
  doi = {10.1103/PhysRevB.103.094434}
}

@article{BourgeoisHope2019Thermal,
  title = {Thermal Conductivity of the Quantum Spin Liquid Candidate {EtMe}$_3${Sb}[{Pd}(dmit)$_2$]$_2$: No Evidence of Mobile Gapless Excitations},
  author = {Bourgeois-Hope, P. and Lalibert{\'e}, F. and Lefran{\c{c}}ois, E. and Grissonnanche, G. and de Cotret, S. Ren{\'e} and Gordon, R. and Kitou, S. and Sawa, H. and Cui, H. and Kato, R. and Taillefer, L. and Doiron-Leyraud, N.},
  journal = {Phys. Rev. X},
  volume = {9},
  number = {4},
  pages = {041051},
  year = {2019},
  month = {Dec},
  doi = {10.1103/PhysRevX.9.041051}
}

@article{Dai2021Spinon,
  title = {Spinon {F}ermi Surface Spin Liquid in a Triangular Lattice Antiferromagnet {$\mathrm{NaYbSe_2}$}},
  author = {Dai, Peng-Ling and Zhang, Gaoning and Xie, Yaofeng and Duan, Chunruo and Gao, Yonghao and Zhu, Zihao and Feng, Erxi and Tao, Zhen and Huang, Chien-Lung and Cao, Huibo and Podlesnyak, Andrey and Granroth, Garrett E. and Everett, Michelle S. and Neuefeind, Joerg C. and Voneshen, David and Wang, Shun and Tan, Guotai and Morosan, Emilia and Wang, Xia and Lin, Hai-Qing and Shu, Lei and Chen, Gang and Guo, Yanfeng and Lu, Xingye and Dai, Pengcheng},
  journal = {Phys. Rev. X},
  volume = {11},
  number = {2},
  pages = {021044},
  year = {2021},
  month = {May},
  doi = {10.1103/PhysRevX.11.021044}
}

@misc{SM,
  note = {See Supplemental Material attached below for realizable lattices, tuning paths, and static fluxes, fourth-order perturbative derivations and explicit-mediator validation, state-preparation parity and effective-temperature calibration, square-to-triangular order, correlator readout, and anisotropic-chain cancellation, finite-size bounds on kagome magnetic and dimer order and finite-temperature spectra, tensor-network breakdown and \figref[c]{fig:finiteT} bond-dimension extrapolations, and magnetic calorimetry, thermometry, and thermal transport protocols\SMincludes.}
}

\clearpage
\onecolumngrid
\begin{center}\textbf{\large Supplemental Material}\end{center}
\vspace{4pt}
\twocolumngrid
\SMmarkstart
\renewcommand{\topfraction}{0.85}
\setcounter{topnumber}{3}
\setcounter{section}{0}\renewcommand{\thesection}{S\arabic{section}}\renewcommand{\theHsection}{S\arabic{section}}
\makeatletter\renewcommand{\p@subsection}{\thesection.}\makeatother
\setcounter{secnumdepth}{2}
\setcounter{equation}{0}\renewcommand{\theequation}{S\arabic{equation}}\renewcommand{\theHequation}{S\arabic{equation}}
\setcounter{figure}{0}\renewcommand{\thefigure}{S\arabic{figure}}\renewcommand{\theHfigure}{S\arabic{figure}}
\setcounter{table}{0}\renewcommand{\thetable}{S\Roman{table}}\renewcommand{\theHtable}{S\Roman{table}}
\section{Lattices, tuning paths, and static fluxes}\label{sec:sm-lattices}

Varying individual coupler amplitudes and mediator detuning signs steers the square transmon grid along the paths of main-text Figs.\,\ref{fig:lattices} and \ref{fig:spinons} and extends it to additional mediated and direct-coupled frustrated lattices with static $0/\pi$ fluxes. Asymmetric red and blue mediator detunings suppress two-mediator resonances, while local qubit detunings cancel site-dependent Lamb shifts to keep all data qubits mutually resonant.

\subsection{Continuous tuning paths and additional realizable lattices}\label{sec:sm-lattices-paths}

On the $45^\circ$-rotated sublattice of main-text \figref{fig:lattices}, nearest neighbors share two mediators and diagonal next-nearest neighbors share one. At uniform $g_{im}=g$ and $\Delta_m=\Delta$, main-text \eqnref{eq:med-hxy} sets the single-mediator exchange $J\equiv -2g^2/\Delta$, so the square lattice has couplings $J_1=2J=-4g^2/\Delta$ and $J_2=J$. Along the square-to-triangular sweep, denoted Line~A, one fixed-orientation coupler on each four-link mediator is scaled by $1-\tau$ for $\tau\in[0,1]$. The untuned diagonal bond stays fixed at $J_{\mathrm{diag}}$, the orthogonal diagonal bond $J_{\mathrm{anti}}$ is suppressed, and one of the two mediator paths on every horizontal and vertical bond $J_{hv}$ weakens. The Hamiltonian thus interpolates continuously from the square $J_1$--$J_2$ limit at $\tau=0$ to the isotropic triangular lattice at $\tau=1$ with bond strengths
\begin{equation}
J_{hv}=\Bigl(1-\frac{\tau}{2}\Bigr)J_1,\quad J_{\mathrm{anti}}=\frac{1-\tau}{2}\,J_1,\quad J_{\mathrm{diag}}=\frac{J_1}{2},
\label{eq:sm-lineA}
\end{equation}
see \figref[a]{fig:sm-lattice-tunability}.

The chain-to-triangular sweep, denoted Line~B, starts from the $\tau=1$ isotropic triangular endpoint at $\lambda=1$, where one fixed-orientation coupler per mediator is off. Scaling the opposite coupler by $\lambda\in[0,1]$ tunes the interchain coupling $J'=\lambda J$ from decoupled one-dimensional XX chains of exchange~$J$ at $\lambda=0$ to the isotropic triangular limit at $\lambda=1$, see \figref[b]{fig:sm-lattice-tunability}.

The breathing-kagome sweep, denoted Line~C, isolates the kagome sublattice by decoupling one quarter of the data qubits and half of the mediators. Up-triangle and down-triangle mediators operate at uniform detuning $\Delta$ with coupler amplitudes $g_{\mathrm{intra}}$ and $g_{\mathrm{inter}}$, generating intratrimer coupling $J_{\mathrm{intra}}$ and intertrimer coupling $J_{\mathrm{inter}}$. With $g_{\mathrm{inter}}\le g_{\mathrm{intra}}$, varying $g_{\mathrm{inter}}$ tunes the breathing ratio $J_{\mathrm{inter}}/J_{\mathrm{intra}}=(g_{\mathrm{inter}}/g_{\mathrm{intra}})^2$, see \figref[c]{fig:sm-lattice-tunability}.

\begin{figure}[tbp]
\centering
\includegraphics[width=\columnwidth]{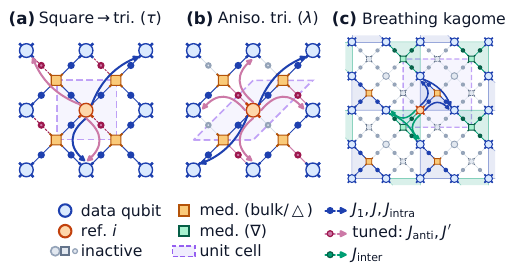}
\caption{\label{fig:sm-lattice-tunability}\textbf{Continuous tuning paths on a square transmon processor.} Data qubits occupy a $45^\circ$-rotated sublattice with the symbol convention of main-text \figref{fig:lattices}; dashed purple lines mark unit cells and gray elements are decoupled. (a)~Line~A: scaling one coupler per four-link mediator by $1-\tau$ in pink suppresses $J_{\mathrm{anti}}$ and weakens $J_{hv}$ relative to untuned blue $J_{\mathrm{diag}}$ bonds, interpolating from the square $J_1$--$J_2$ to the isotropic triangular lattice. (b)~Line~B: disabling one coupler per mediator and scaling the opposite pink link by $\lambda$ tunes interchain exchange $J'=\lambda J$ between blue chains of coupling~$J$. (c)~Line~C: amber up-triangle and mint-green down-triangle mediators independently set intratrimer $J_{\mathrm{intra}}$ and intertrimer $J_{\mathrm{inter}}$ along the breathing kagome sweep.}
\end{figure}

\begin{figure}[tbp]
\centering
\includegraphics[width=\columnwidth]{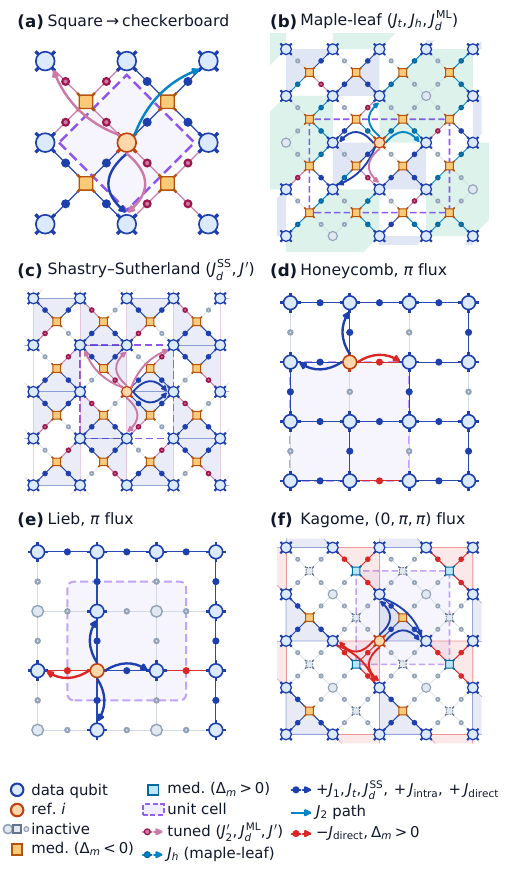}
\caption{\label{fig:sm-lattice-flux}\textbf{Additional geometries and static $0/\pi$-flux lattices.} (a)~Checkerboard: scaling alternate mediators in a $\sqrt{2}\times\sqrt{2}$ cell tunes pink $J_2'$ against sky-blue $J_2$. (b)~Maple-leaf: $1/7$ qubit depletion uses two- and three-link mediators for triangle $J_t$, hexagon $J_h$, and dimer $J_d^{\mathrm{ML}}$ bonds. (c)~Shastry--Sutherland: three-link mediators set dimer $J_d^{\mathrm{SS}}$ and interdimer $J'$ bonds, distinct from the Line~B~$J'$. (d,e)~Honeycomb and Lieb arrays with direct couplers $\pm J_{\mathrm{direct}}$, disabling alternate vertical links in~(d) or $1/4$ qubits in~(e); one red bond per magnetic cell threads $\pi$ flux. (f)~Staggered $(0,\pi,\pi)$ kagome flux from $\Delta_\triangle<0$ up-triangle and $\Delta_\nabla>0$ down-triangle mediators inverting down-triangle links in red.}
\end{figure}

Beyond Lines~A--C, selective coupler tuning and qubit depletion in the mediated architecture also access checkerboard, maple-leaf, and Shastry--Sutherland geometries. When all active transmons are tuned onto mutual resonance, native couplers along the physical processor axes couple nearest neighbors directly with swap amplitude $g_{\mathrm{direct}}$ and XY exchange $J_{\mathrm{direct}}=2g_{\mathrm{direct}}$. Selective bond or site removal in this unmediated mode produces brickwall honeycomb and Lieb lattices, see \figref[a--e]{fig:sm-lattice-flux}.

\subsection{Static \texorpdfstring{$0/\pi$}{0/pi} fluxes and Lamb-shift compensation}\label{sec:sm-lattices-flux}

Because mediated exchange in main-text \eqnref{eq:med-hxy} scales as $-1/\Delta_m$, switching a mediator from red detuning $\Delta_m<0$ to blue detuning $\Delta_m>0$ flips its bond signs. Inverting a direct coupler similarly reverses $J_{\mathrm{direct}}$ to $-J_{\mathrm{direct}}$. Relative to uniform antiferromagnetic couplings $J_b>0$, any plaquette $p$ bounded by an odd number of inverted bonds satisfies $\prod_{b\in p}\mathrm{sgn}\,J_b<0$ and carries a static Peierls flux $\Phi_p=\pi$~\cite{Struck2011Quantum}. On honeycomb and Lieb arrays, one inverted direct bond per magnetic unit cell threads uniform $\pi$ flux. On the kagome lattice, pairing red-detuned up-triangle mediators $\Delta_\triangle<0$ with blue-detuned down-triangle mediators $\Delta_\nabla>0$ imprints staggered fluxes $(\Phi_\triangle,\Phi_\nabla,\Phi_{\mathrm{hex}})=(0,\pi,\pi)$ across up triangles, down triangles, and hexagons, see \figref[d--f]{fig:sm-lattice-flux}.

Mixing red- and blue-detuned mediators can bring doubly excited two-mediator states into resonance with the mediator vacuum when $\Delta_m+\Delta_{m'}\approx 0$. Avoiding these resonances requires asymmetric detunings with $|\Delta_m+\Delta_{m'}|$ far above the exchange bandwidth, of order $z|J|$ with $z=4$ on the kagome lattice and $z=6$ on the triangular lattice, or the effective coupling sum $4|J_1|+4|J_2|=12|J|$ on the square $J_1$--$J_2$ lattice. The single-mediator exchange magnitude $|J|=2g_{im}^2/|\Delta_m|$ stays equal across red- and blue-detuned mediators upon rescaling $g_{im}\propto\sqrt{|\Delta_m|}$.

Virtual mediator excitations also induce coordination-dependent on-site Lamb shifts $\delta\omega_i=-\sum_{m\in\mathcal{M}_i}g_{im}^2/\Delta_m$, summed over the set $\mathcal{M}_i$ of mediators coupled to data qubit~$i$. A local $Z$ detuning $-\delta\omega_i$ on each data qubit cancels these shifts and keeps all data qubits mutually resonant.

\section{Fourth-order effective Hamiltonian and explicit-mediator validation}\label{sec:sm-pt}

At finite coupling-to-detuning ratios $g/|\Delta|$, fourth-order virtual mediator processes renormalize the leading-order XY exchange of main-text \eqnref{eq:med-hxy} and generate subleading Ising, correlated-hopping, and ring-exchange interactions. We derive these Schrieffer--Wolff couplings across the geometries of main-text \figref{fig:lattices} and \smsec{sec:sm-lattices}, then test the second-order effective model against full-circuit density-matrix renormalization group (DMRG) calculations.

\subsection{Model}\label{sec:sm-pt-model}
We treat data qubits~$i$ and mediators~$m$ as hard-core spins with raising and lowering operators $S_u^\pm$ and occupations $n_u=\tfrac12+S_u^z$ for $u=i,m$. In the frame rotating at the data-qubit frequency, the full circuit Hamiltonian is
\begin{equation}
H=\sum_m \Delta_m n_m+\sum_m\sum_{i\in\partial m} g_{im}\bigl(S_i^+ S_m^-+S_m^+ S_i^-\bigr),
\label{eq:sm-pt-hfull}
\end{equation}
where $\Delta_m \equiv \omega_m - \omega_{\mathrm{data}}$ is the mediator detuning, $\partial m$ is the set of $z_m=|\partial m|$ connected data qubits, and $g_{im}$ is the real qubit--mediator coupling. The Hamiltonian conserves total excitation number $\sum_u n_u$.

Let $\mathcal{M}_i$ be the set of mediators coupled to qubit~$i$, $\mathcal{P}_{ij}=\mathcal{M}_i\cap\mathcal{M}_j$ those shared by qubits $i$ and~$j$, and $L_m=\sum_{i\in\partial m}g_{im}S_i^-$ the collective data-qubit lowering operator for mediator~$m$. Splitting $H=H_0+V$ into $H_0=\sum_m\Delta_m n_m$ and
\begin{equation}
V=T_++T_-,\qquad T_+=\sum_m S_m^+L_m,\quad T_-=T_+^\dagger,
\end{equation}
separates $V$ into terms $T_\pm$ that change the mediator excitation number $\hat N_{\mathrm{m}}=\sum_m n_m$ by $\pm 1$.

\subsection{Fourth-order Schrieffer--Wolff perturbation theory}\label{sec:sm-pt-heff}
\begin{figure}[tbp]
\centering
\includegraphics[width=\columnwidth]{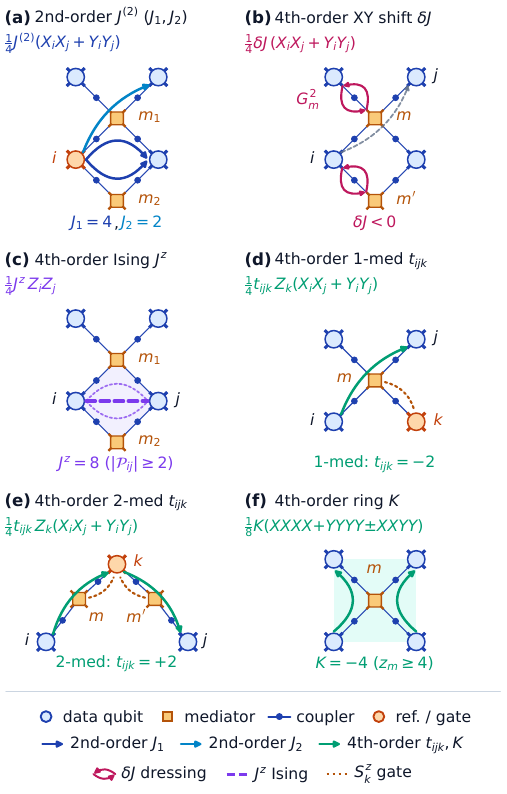}
\caption{\label{fig:sm-pt-pathways}\textbf{Virtual mediator pathways up to fourth order.} Linked Schrieffer--Wolff couplings at uniform red detuning $\Delta<0$ and equal coupling~$g$, in units of $g^2/|\Delta|$ in~(a) and $g^4/|\Delta|^3$ in~(b)--(f) with Pauli operators $(X_i,Y_i,Z_i)=2(S_i^x,S_i^y,S_i^z)$. (a)~Second-order XY exchange $J^{(2)}_{ij}$ across two shared mediators for~$J_1$ and one for~$J_2$. (b)~Fourth-order XY dressing $\delta J_{ij}<0$ from excursions through shared and endpoint-adjacent mediators. (c)~Ising interaction $J^z_{ij}$ between qubit pairs sharing at least two mediators. (d,e)~Competing one- and two-mediator pathways generating correlated hopping $t_{ijk}$ gated by spectator~$k$. (f)~Four-qubit ring exchange $K_{ab,cd}$ on mediators of degree $z_m\ge 4$.}
\end{figure}

We operate in the dispersive regime $|g_{im}|\ll|\Delta_m|$ away from the two-mediator resonances of \smsec{sec:sm-lattices}. Let $\Pi_0$ project onto the mediator vacuum $\hat N_{\mathrm{m}}=0$ and $Q=1-\Pi_0$ onto excited-mediator states, detuned from the vacuum by at least $\min_m|\Delta_m|$. With an anti-Hermitian generator $S$ and resolvent $R=-QH_0^{-1}Q$, the canonical Schrieffer--Wolff expansion $H_{\mathrm{eff}}=\Pi_0 e^SHe^{-S}\Pi_0=\sum_k H^{(k)}$ gives~\cite{Bravyi2011Schrieffer}
\begin{equation}
\begin{aligned}
H^{(2)}&=\Pi_0VRV\Pi_0,\\
H^{(4)}&=\Pi_0VRVRVRV\Pi_0\\
&\quad-\tfrac12\bigl\{\Pi_0VR^2V\Pi_0,\,\Pi_0VRV\Pi_0\bigr\},
\end{aligned}
\label{eq:sm-pt-sw}
\end{equation}
while odd orders vanish, $H^{(3)}=H^{(5)}=0$, because $V$ changes $\hat N_{\mathrm{m}}$ by $\pm 1$ with no direct qubit--qubit couplings. The anticommutator preserves Hermiticity and cancels unlinked two-mediator paths; only linked processes survive, see \figref{fig:sm-pt-pathways}.

\textit{Second order.}---Single-mediator virtual processes produce
\begin{equation}
\begin{aligned}
H^{(2)}&=-\sum_m\frac{L_m^\dagger L_m}{\Delta_m}\\
&=\sum_{i<j}J^{(2)}_{ij}\bigl(S_i^xS_j^x+S_i^yS_j^y\bigr)+\sum_i\delta\omega_i n_i,
\end{aligned}
\label{eq:sm-pt-heff2}
\end{equation}
with effective couplings and Lamb shifts
\begin{equation}
J^{(2)}_{ij}=-\sum_{m\in\mathcal{P}_{ij}}\frac{2g_{im}g_{jm}}{\Delta_m},\qquad \delta\omega_i=-\sum_{m\in\mathcal{M}_i}\frac{g_{im}^2}{\Delta_m}.
\label{eq:sm-pt-jeff}
\end{equation}
At this order, \eqnref{eq:sm-pt-heff2,eq:sm-pt-jeff} reproduce main-text \eqnref{eq:med-hxy} once local detunings compensate the site-dependent shifts $\delta\omega_i$, see \smsec{sec:sm-lattices}.

\textit{Fourth order.}---Because $R$ annihilates the mediator vacuum, $\Pi_0VRVRVRV\Pi_0=\Pi_0T_-RT_-RT_+RT_+\Pi_0$ excites two virtual mediators and then de-excites both. The hard-core constraint $(S_m^+)^2=0$ forbids double occupancy on a single mediator and restricts intermediate states to distinct pairs $m\neq m'$. For the two excitation orders that de-excite $m'$ before~$m$, $[L_m,L_{m'}]=0$ brings both operator products to $L_m^\dagger L_{m'}^\dagger L_{m'}L_m$, while their energy denominators combine via
\begin{equation*}
\frac{1}{\Delta_m(\Delta_m+\Delta_{m'})\Delta_m} + \frac{1}{\Delta_m(\Delta_m+\Delta_{m'})\Delta_{m'}} = \frac{1}{\Delta_m^2\Delta_{m'}}.
\end{equation*}
Summing over all ordered pairs $m\neq m'$ alongside the anticommutator renormalization term gives
\begin{equation*}
\begin{aligned}
&\Pi_0VRVRVRV\Pi_0=-\sum_{m\neq m'}\frac{L_m^\dagger L_{m'}^\dagger L_{m'}L_m}{\Delta_m^2\Delta_{m'}},\\
&-\tfrac12\bigl\{\Pi_0VR^2V\Pi_0,\,\Pi_0VRV\Pi_0\bigr\}\\
&\qquad=\sum_{m,m'}\frac{\{L_m^\dagger L_m,\,L_{m'}^\dagger L_{m'}\}}{2\Delta_m^2\Delta_{m'}}.
\end{aligned}
\end{equation*}
In the anticommutator, the $m=m'$ terms survive because $\Pi_0VRVRVRV\Pi_0$ has no $m=m'$ part. For $m\neq m'$, reordering via $\bigl[L_m,L_{m'}^\dagger\bigr]=-2Z_{mm'}$ cancels the unlinked $L_m^\dagger L_{m'}^\dagger L_{m'}L_m$ terms against $\Pi_0VRVRVRV\Pi_0$. Only the $m=m'$ renormalization terms and linked $m\neq m'$ commutators remain in
\begin{equation}
\begin{aligned}
H^{(4)}&=\sum_m\frac{\bigl(L_m^\dagger L_m\bigr)^2}{\Delta_m^3}\\
&\quad-2\sum_{m<m'}w_{mm'}\bigl(L_m^\dagger Z_{mm'}L_{m'}+\mathrm{h.c.}\bigr),
\end{aligned}
\label{eq:sm-pt-heff4}
\end{equation}
where $Z_{mm'}=\sum_{k\in\partial m\cap\partial m'}g_{km}g_{km'}S_k^z$, and $w_{mm'}=(\Delta_m+\Delta_{m'})/(2\Delta_m^2\Delta_{m'}^2)$ simplifies to $1/\Delta^3$ at uniform detuning $\Delta_m=\Delta$.

\textit{Operator content.}---Normal ordering \eqnref{eq:sm-pt-heff4} and substituting $S_k^+S_k^-=\tfrac12+S_k^z$ gives, up to one-body $S_i^z$ shifts and a constant,
\begin{equation}
\begin{aligned}
H^{(4)}&\simeq\sum_{i<j}\bigl[\delta J_{ij}\bigl(S_i^xS_j^x+S_i^yS_j^y\bigr)+J^z_{ij}S_i^zS_j^z\bigr]\\
&\quad+\sum_{k}\sum_{i<j}t_{ijk}\,S_k^z\bigl(S_i^+S_j^-+\mathrm{h.c.}\bigr)\\
&\quad+\sum K_{ab,cd}\bigl(S_a^+S_b^+S_c^-S_d^-+\mathrm{h.c.}\bigr),
\end{aligned}
\label{eq:sm-pt-hspin}
\end{equation}
where $i,j,k$ are distinct and the ring-exchange sum runs over the three unordered pair partitions $\{\{a,b\},\{c,d\}\}$ of each four-qubit subset $\{a,b,c,d\}$ coupled to a shared mediator, see \figref[f]{fig:sm-pt-pathways}. We set $g_{um}=0$ for $u\notin\partial m$, define $G_m^2=\sum_{u\in\partial m}g_{um}^2$, and let $\{m,m'\}_{X}$ denote unordered pairs of distinct mediators sharing qubit set~$X$. The fourth-order couplings then read
\begin{align}
\delta J_{ij}&=2\!\!\sum_{m\in\mathcal{P}_{ij}}\!\!g_{im}g_{jm}\Bigl[\frac{2G_m^2-g_{im}^2-g_{jm}^2}{\Delta_m^3}\notag\\
&\quad+\sum_{e=i,j}\,\sum_{m'\in\mathcal{M}_e\setminus m}w_{mm'}\,g_{em'}^2\Bigr],\label{eq:sm-pt-dj4}\\
J^z_{ij}&=-8\sum_{\{m,m'\}_{ij}}w_{mm'}\,g_{im}g_{im'}g_{jm}g_{jm'},\label{eq:sm-pt-jzz}\\
t_{ijk}&=\sum_{m}\frac{2g_{km}^2g_{im}g_{jm}}{\Delta_m^3}-2\sum_{\{m,m'\}_{k}}w_{mm'}g_{km}g_{km'}\notag\\
&\quad\times\bigl(g_{im}g_{jm'}+g_{im'}g_{jm}\bigr),\label{eq:sm-pt-t}\\
K_{ab,cd}&=\sum_{m}\frac{4g_{am}g_{bm}g_{cm}g_{dm}}{\Delta_m^3}.\label{eq:sm-pt-ring}
\end{align}

From \eqnref{eq:sm-pt-dj4,eq:sm-pt-jzz,eq:sm-pt-t,eq:sm-pt-ring}, nonzero Ising exchange $J^z_{ij}$ requires at least two shared mediators, while ring exchange $K_{ab,cd}$ requires a mediator of degree $z_m\ge 4$. For qubit pairs with $\mathcal{P}_{ij}=\varnothing$, all two-body and ring couplings vanish, so only two-mediator correlated hopping $t_{ijk}$ gated by $S_k^z$ survives, see \figref[c--f]{fig:sm-pt-pathways}.

\subsection{Bare fourth-order couplings across lattices}\label{sec:sm-pt-lattices}

Table\,\ref{tab:sm-pt-lattices} lists bulk couplings on mediated bonds with total XY exchange $J_{ij}=J^{(2)}_{ij}+\delta J_{ij}$; unmediated $\mathcal{P}_{ij}=\varnothing$ pairs carry only two-mediator $t_{ijk}$ and are omitted.

\begin{table*}[tbp]
\caption{\label{tab:sm-pt-lattices}\textbf{Bulk effective couplings of \eqnref{eq:sm-pt-heff2,eq:sm-pt-hspin} up to fourth order.} Entries assume uniform red detuning $\Delta<0$ and baseline coupling~$g$, with all signs reversing for $\Delta>0$. Second-order $J^{(2)}$ is in units of $g^2/|\Delta|$; fourth-order $\delta J$, $J^z$, $t$, and ring exchange $K$ per four-link plaquette are in units of $g^4/|\Delta|^3$. Tuning parameters are $s=1-\tau$ on Line~A, $\lambda$ on Line~B, and $\mu=g_{\mathrm{inter}}/g_{\mathrm{intra}}$ on Line~C. Multiple $t$ values denote inequivalent spectators~$k$, each summing the one- and two-mediator pathways of \figref[d,e]{fig:sm-pt-pathways}.}
\begin{tblr}{width=\textwidth, colspec={@{}X[1.7,l] X[1.55,l] c X[1.2,c] c X[1.15,c] c@{}}, colsep=4pt, row{1}={font=\bfseries}, rowsep=0.8pt,
  cells={font=\footnotesize}, hline{1,Z}={0.08em}, hline{2}={0.05em}, hline{4,7,8,10}={0.03em}}
Lattice & Bond & $J^{(2)}$ & $\delta J$ & $J^z$ & $t$ & $K$ \\
Square $J_1$--$J_2$ & nearest ($J_1$) & $4$ & $-48$ & $8$ & $0$ & \SetCell[r=2]{c} $-4$ \\
 & diagonal ($J_2$) & $2$ & $-24$ & $0$ & $4$ & \\
Square$\to$triangular (Line~A) & horizontal/vertical ($J_{hv}$) & $2(1{+}s)$ & $-2(8{+}10s{+}4s^2{+}2s^3)$ & $8s$ & $\pm 2(1{-}s),\,\pm 2s(1{-}s)$ & \SetCell[r=3]{c} $-4s$ \\
 & diagonal ($J_{\mathrm{diag}}$) & $2$ & $-2(8{+}4s^2)$ & $0$ & $4s\pm 2(1{-}s^2)$ & \\
 & orthogonal diagonal ($J_{\mathrm{anti}}$) & $2s$ & $-4s(5{+}s^2)$ & $0$ & $2(1{+}s^2)$ & \\
Triangular & nearest ($J$) & $2$ & $-16$ & $0$ & $-2,\,+2$ & $0$ \\
Anisotropic triangular (Line~B) & chain ($J$) & $2$ & $-8(1{+}\lambda^2)$ & $0$ & $\pm 2\lambda^2$ & $0$ \\
 & interchain ($J'$) & $2\lambda$ & $-4\lambda(3{+}\lambda^2)$ & $0$ & $\pm 2\lambda$ & $0$ \\
Breathing kagome (Line~C) & intratrimer ($J_{\mathrm{intra}}$) & $2$ & $-4(2{+}\mu^2)$ & $0$ & $-2$ & $0$ \\
 & intertrimer ($J_{\mathrm{inter}}$) & $2\mu^2$ & $-4\mu^2(1{+}2\mu^2)$ & $0$ & $-2\mu^4$ & $0$ \\
\end{tblr}
\end{table*}

At the nominal working point $g/|\Delta|=0.2$, the bare fourth-order XY shift $\delta J/J^{(2)}$ in \tabref{tab:sm-pt-lattices} reaches $-48\%$ on the square $J_1$--$J_2$ lattice, $-32\%$ on the triangular lattice, and $-24\%$ on isotropic kagome at $\mu=1$. On the square lattice, this uniform shift rescales $J_1$ and $J_2$ identically so that $J_2/J_1=1/2$ remains exact; the other fourth-order terms are $J^z/J_1^{(2)}=+8\%$, diagonal gated hopping~$t$, and ring exchange~$K$. Scaling one coupler per mediator along Line~A suppresses $J^z$ and $K$ linearly toward the triangular endpoint. On the triangular and kagome lattices, every mediator has degree $z_m=3$, so $K=0$, while every qubit pair shares at most one mediator, so $J^z=0$ at fourth order in the hard-core limit.

Hardware calibration absorbs these fourth-order XY shifts directly: adjusting relative coupler strengths compensates unequal shifts across bond classes along Lines~A--C, and expressing evolution times in units of $1/J$ references the dressed exchange scale. At $g/|\Delta|=0.2$, this reduced exchange lengthens the bare second-order nanosecond conversions of main-text \figref{fig:ramps} by less than a factor of two. Additional corrections from finite transmon anharmonicity lie outside the hard-core limit of \eqnref{eq:sm-pt-hfull}.

\subsection{Full-circuit DMRG validation with explicit mediators}\label{sec:sm-mediators-dmrg}

\begin{figure}[tbp]
\centering
\includegraphics[width=\columnwidth]{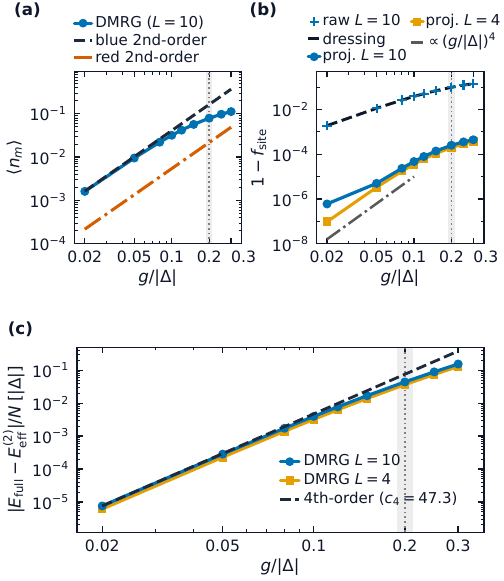}
\caption{\label{fig:sm-mediator-validation}\textbf{Full-circuit DMRG validation of $H^{(2)}_{\mathrm{eff}}$ with explicit mediators.} Open square $L\times L$ grids for $L=4$ and~$10$, up to $N=100$ data qubits and $117$ mediators, at blue detuning $\Delta>0$; vertical dotted lines mark $g/|\Delta|=0.2$. (a)~Mean $L=10$ mediator occupation $\langle n_m\rangle$ versus blue- and red-detuned leading-order predictions. (b)~Raw $L=10$ per-site infidelity $1-f^{\mathrm{full}}_{\mathrm{site}}$, vacuum dressing $1-p_0^{1/N}$, and vacuum-projected $1-f^{\mathrm{proj}}_{\mathrm{site}}$ for $L=4$ and~$10$ with a $(g/|\Delta|)^4$ guide; the two lowest-coupling $L=10$ points are bond-dimension upper bounds. (c)~Per-site ground-state energy discrepancy $|E_{\mathrm{full}}-E^{(2)}_{\mathrm{eff}}|/N$ in units of $|\Delta|$ for $L=4$ and~$10$ with a fourth-order guide $c_4(g/|\Delta|)^4$ matched at $L=10$, $g/|\Delta|=0.02$.}
\end{figure}

To validate $H^{(2)}_{\mathrm{eff}}\equiv H^{(2)}$ of \eqnref{eq:sm-pt-heff2} nonperturbatively against the full hard-core model \eqnref{eq:sm-pt-hfull}, we work at blue detuning $\Delta>0$. There the mediator vacuum sits in the lowest-energy manifold accessible to ground-state DMRG, whereas for $\Delta<0$ it lies in an excited manifold. We compute ground states on open square $L\times L$ grids for $L=4$ and~$10$ after dropping the four inert single-link corner mediators via $\mathrm{U}(1)$-conserving DMRG in \texttt{MPSKit.jl} at bond dimension $\chi\le 4096$ and singular-value cutoff $10^{-10}$~\cite{MPSKit}. All simulations target half filling $\sum_u n_u=N/2$, which reduces to $S^z_{\mathrm{tot}}=0$ on the data qubits in the mediator vacuum.

To leading order, the virtual occupation of mediator~$m$ is
\[
\langle n_m\rangle = \frac{\langle L_m^\dagger L_m\rangle}{\Delta^2} = \frac{g^2}{\Delta^2}\Bigl[\sum_{k\in\partial m}\langle n_k\rangle + \sum_{k\neq k'\in\partial m}\langle S_k^+ S_{k'}^-\rangle\Bigr].
\]
Virtual hopping amplitudes onto mediator~$m$ interfere constructively in the blue-detuned ferromagnet, where $J^{(2)}<0$ makes every cross term $\langle S_k^+ S_{k'}^-\rangle$ positive, and destructively in the red-detuned antiferromagnet, where $J^{(2)}>0$ drives the net cross-term sum on each mediator negative even though individual diagonal-pair terms can be positive. On the $L=10$ grid, higher-order renormalization pulls the full blue-detuned occupation below the leading-order ferromagnetic curve, while destructive interference places the red-detuned antiferromagnetic estimate far lower, see \figref[a]{fig:sm-mediator-validation}.

We quantify total and per-site fidelities between the full-circuit ground state $|\Psi_{\mathrm{full}}\rangle$ and the effective ground state $|\Psi^{(2)}_{\mathrm{eff}}\rangle$, embedded in the mediator vacuum via $\Pi_0|\Psi^{(2)}_{\mathrm{eff}}\rangle=|\Psi^{(2)}_{\mathrm{eff}}\rangle$, as
\[
\begin{aligned}
F_{\mathrm{full}}&=|\langle\Psi^{(2)}_{\mathrm{eff}}|\Psi_{\mathrm{full}}\rangle|^2, & f^{\mathrm{full}}_{\mathrm{site}}&=F_{\mathrm{full}}^{1/N},\\
F_{\mathrm{proj}}&=|\langle\Psi^{(2)}_{\mathrm{eff}}|\Psi_{\mathrm{proj}}\rangle|^2, & f^{\mathrm{proj}}_{\mathrm{site}}&=F_{\mathrm{proj}}^{1/N},\\
|\Psi_{\mathrm{proj}}\rangle&=\frac{\Pi_0|\Psi_{\mathrm{full}}\rangle}{\sqrt{p_0}}, & p_0&=\|\Pi_0|\Psi_{\mathrm{full}}\rangle\|^2,
\end{aligned}
\]
where $|\Psi_{\mathrm{proj}}\rangle$ is the normalized vacuum-projected state with weight $p_0$. The factorization $F_{\mathrm{full}}=p_0 F_{\mathrm{proj}}$ makes the raw per-site infidelity $1-f^{\mathrm{full}}_{\mathrm{site}}$ closely track the vacuum-dressing contribution $1-p_0^{1/N}$. Projecting onto the mediator vacuum suppresses the per-site infidelity by more than two orders of magnitude onto an almost $L$-independent $(g/|\Delta|)^4$ scaling, see \figref[b]{fig:sm-mediator-validation}. At $L=10$ and $g/|\Delta|=0.2$, the $\chi=4096$ calculation is converged and attains $f^{\mathrm{proj}}_{\mathrm{site}}\approx 0.99975$ and $F_{\mathrm{proj}}\approx 0.975$; bond-dimension truncation affects only the $g/|\Delta|\le 0.05$ points.

Before hardware readout, ramping all couplers uniformly to zero over $t_{\mathrm{off}}\approx 10$--$15\,\mathrm{ns}$ with $|\Delta|t_{\mathrm{off}}\gg 1$ adiabatically undresses the virtual mediators. This turn-off ramp avoids postselection on the mediator vacuum and leaves only a calibrated evolution-time offset.

Across $g/|\Delta|\le 0.3$, the per-site ground-state energy discrepancy $|E_{\mathrm{full}}-E^{(2)}_{\mathrm{eff}}|/N$ scales as $(g/|\Delta|)^4$ at small coupling, consistent with $H^{(3)}=0$, and softens toward cubic scaling by $g/|\Delta|\approx 0.3$, see \figref[c]{fig:sm-mediator-validation}. At $L=10$ and $g/|\Delta|=0.2$, $|E_{\mathrm{full}}|$ lies $23\%$ below $|E^{(2)}_{\mathrm{eff}}|$. Finite-cluster boundaries and resummation starting at sixth order cut this shift to less than half the $48\%$ bulk bare fourth-order reduction. The projected per-site fidelity still exceeds $99.9\%$ despite this energy-scale shift: uniform fourth-order rescaling of $J_1$ and $J_2$ leaves the $J_2/J_1=1/2$ ferromagnetic ground state nearly unchanged, while $J^z/J_1^{(2)}=+8\%$ and multi-spin terms remain subleading.

\section{State-preparation parity and effective-temperature calibration}\label{sec:sm-state-prep}

Throughout this section, $J_{\mathrm{NN}}$ denotes the dominant nearest-neighbor exchange for the state-preparation benchmarks of main-text \figref{fig:ramps}, equal to $J_1$ on the square $J_1$--$J_2$ lattice and $J=J_1/2$ on the isotropic triangular and kagome lattices.

\subsection{Initial Hamiltonians, parity protection, and ramp scaling}\label{sec:sm-ramps}

Quasi-adiabatic sweeps evolve open-boundary clusters within the $S^z_{\mathrm{tot}}=0$ sector under $H(\zeta)=[1-\Lambda(\zeta)]H_{\mathrm{init}}+\Lambda(\zeta)H_{\mathrm{XY}}$ with $H_{\mathrm{init}}\in\{H_{\mathrm{dimer}},H_{\mathrm{stag}}\}$, normalized ramp time $\zeta=t/T_{\mathrm{ramp}}\in[0,1]$, $\Lambda(0)=0$, and $\Lambda(1)=1$. We compare a nearest-neighbor singlet-dimer covering $\mathcal{D}$ against a balanced staggered N\'eel start generated by
\begin{equation}
\begin{aligned}
H_{\mathrm{dimer}} &= \sum_{(i,j)\in\mathcal{D}} J_{\mathrm{NN}}\bigl(S_i^x S_j^x + S_i^y S_j^y\bigr),\\
H_{\mathrm{stag}} &= J_{\mathrm{NN}} \sum_i (-1)^{p_i} S_i^z,
\end{aligned}
\label{eq:sm-ramp-h0}
\end{equation}
where $p_i\in\{0,1\}$ forms a checkerboard on square clusters and alternating two-sublattice rows on triangular and kagome clusters. The ground state of $H_{\mathrm{dimer}}$ places nearest-neighbor spin singlets $(|\uparrow_i\downarrow_j\rangle-|\downarrow_i\uparrow_j\rangle)/\sqrt{2}$ on bonds $(i,j)\in\mathcal{D}$, while that of $H_{\mathrm{stag}}$ is a staggered $Z$ product state. Because both $H_{\mathrm{dimer}}$ and $H_{\mathrm{XY}}$ carry exchange weight $J_{\mathrm{NN}}$ on every bond $(i,j)\in\mathcal{D}$, the interpolation $H(\zeta)$ holds those dimer bonds fixed at $J_{\mathrm{NN}}$ while turning on all remaining couplers with weight $\Lambda(\zeta)$. We benchmark ramp convergence against the residual energy density $\Delta E/N = (\langle H_{\mathrm{XY}}\rangle - E_0)/N \le 0.01\,J_{\mathrm{NN}}$ above the DMRG ground-state energy $E_0$ and the per-site fidelity $f_{\mathrm{site}} = P^{1/N} \ge 0.99$. Here $P$ is the total weight in the target ground-state manifold: the unique valence-bond crystal (VBC) state on even-$N$ square clusters, the $\mathbb{Z}_2$ chiral doublet on triangular clusters, and DMRG eigenstates with $E_k-E_0<10^{-2}\,J$ on kagome.

\begin{figure}[tbp]
    \centering
    \includegraphics[width=\columnwidth]{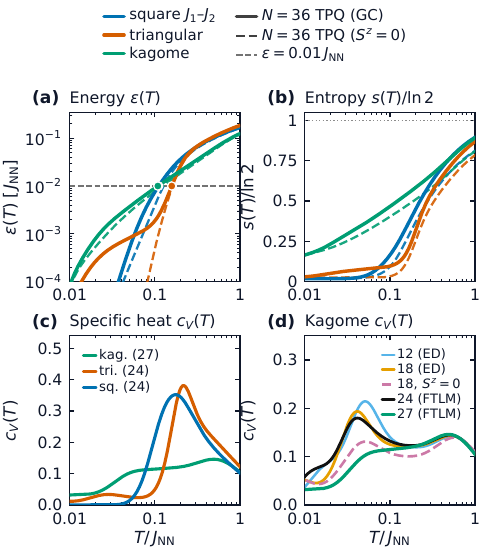}
    \caption{\label{fig:sm-thermodynamics}\textbf{Equilibrium thermodynamics, specific heat, and effective-temperature calibration.} (a)~Excitation-energy density $\varepsilon(T)=(E-E_0)/N$ from thermal pure quantum cooling on periodic $N=36$ tori for $6\times 6$ square $J_1$--$J_2$ and triangular clusters and the $C_6$ kagome torus: solid grand-canonical and dashed $S^z_{\mathrm{tot}}=0$ curves, with filled circles marking $\varepsilon=0.01\,J_{\mathrm{NN}}$. (b)~Per-site entropy $s(T)/\ln 2$ on the same $N=36$ clusters; the dotted line marks $s(\infty)/\ln 2=1$. (c)~Zero-field grand-canonical per-site specific heat $c_V(T)$ from finite-temperature Lanczos calculations for $N=24$ square $J_1$--$J_2$ and triangular clusters and $N=27$ kagome. (d)~Finite-size convergence of kagome $c_V(T)$ from grand-canonical exact diagonalization at $N=12$ and~$18$, the $N=18$ canonical $S^z_{\mathrm{tot}}=0$ sector, and finite-temperature Lanczos calculations at $N=24$ and~$27$.}
\end{figure}

Both $H_{\mathrm{XY}}$ and $H_{\mathrm{dimer}}$ commute with the global spin-flip parity $\mathcal{P}_x=\prod_i (2S_i^x)$. Since each singlet carries $\mathcal{P}_x=-1$, the dimer start stays locked in the target ground-state sector $\mathcal{P}_x=(-1)^{N/2}$ throughout the ramp, whereas $H_{\mathrm{stag}}$ anticommutes with $\mathcal{P}_x$ and yields a parity-mixed initial state. On square and triangular grids we initialize $\mathcal{D}$ with row-by-row serpentine coverings. On kagome we also test dimer matchings chosen to maximize the target ground-state bond energy $-\sum_{(i,j)\in\mathcal{D}}\langle S_i^x S_j^x+S_i^y S_j^y\rangle$; these optimized coverings reach $f_{\mathrm{site}}\ge 0.99$ fastest for $N\ge 42$.

Alongside polynomial schedules $\Lambda_p(\zeta)=1-(1-\zeta)^p$ for $p=1,2,3$, we evaluate local-adiabatic schedules $d\Lambda/d\zeta\propto\chi_F(\Lambda)^{-1/2}$ shaped by small-cluster DMRG fidelity susceptibilities $\chi_F(\Lambda)$~\cite{Roland2002Quantum,Gu2009Fidelity,Kim2024Variational}. Time evolution uses the time-dependent variational principle (TDVP), first growing the bond dimension from the initial low-entanglement state up to $\chi=1024$ via two-site sweeps before continuing with one-site TDVP~\cite{Haegeman2016}. All runs use at least $200$ time steps with $\Delta t\le 0.1/J_{\mathrm{NN}}$ and a singular-value cutoff of $10^{-10}$, tightened to $10^{-12}$ on kagome. On the largest clusters, $N=100$ on the square and triangular lattices and $N=48$--$90$ on kagome, doubling the bond dimension from $\chi=512$ to $1024$ shifts $\Delta E/N$ by at most $3.0\times 10^{-3}\,J_{\mathrm{NN}}$ and $f_{\mathrm{site}}$ by at most $4.5\times 10^{-3}$.

On kagome, smoothed cubic and local-adiabatic ramps bypass the fidelity plateau of linear $p=1$ sweeps to achieve $f_{\mathrm{site}}\ge 0.99$. By contrast, parity-mixing N\'eel starts take more than $10\times$ longer to reach $\Delta E/N\le 0.01\,J$ and never attain $f_{\mathrm{site}}\ge 0.99$ up to $T_{\mathrm{ramp}}=100/J$. N\'eel product states also start at $\langle H_{\mathrm{XY}}\rangle = 0$, above the $-J_{\mathrm{NN}}/4$ per site of the dimer covering.

Over $N=16$--$100$, log-space fits to the fastest dimer-ramp durations reaching $f_{\mathrm{site}}\ge 0.99$ yield $T_{\mathrm{ramp}}=(10.7\pm 0.5)/J_1$ on square clusters and $(0.56\pm 0.04)N/J$ on triangular clusters. On kagome over $N=18$--$90$, the duration meeting the energy threshold scales as $(2.34\pm 0.14)N^{0.135\pm 0.015}/J$, which gives $83\,\mathrm{ns}$ at $N=75$ under the representative bare second-order kagome coupling $J/2\pi = 8\,\mathrm{MHz}$ of main-text Sec.\,\ref{sec:prep}. The kagome fidelity exponent is poorly constrained, $1.85\pm 0.43$ when including two-leg strips compared with $0.98\pm 0.90$ across wider clusters with $N_y\ge 3$ unit-cell rows, yet at the same coupling both fits interpolate to ${\approx}1.7\,\mu\mathrm{s}$ at $N=75$, see main-text \figref{fig:ramps}.

\subsection{Effective-temperature proxy and specific heat}\label{sec:sm-finiteT-teff}

To convert a post-ramp residual energy density $\varepsilon\equiv\Delta E/N$ into an effective temperature $T_{\mathrm{eff}}(\varepsilon)$, we invert the equilibrium excitation-energy density $\varepsilon(T)=[E(T)-E_0]/N$. We generate periodic $N=36$ torus baselines via thermal pure quantum (TPQ) cooling at step $\Delta\beta=0.02/J_{\mathrm{NN}}$ averaged over $2$--$4$ random samples per $S^z_{\mathrm{tot}}$ sector~\cite{Sugiura2012Thermal}. Exact diagonalization (ED) for $N\le 20$ and the state-deflated finite-temperature Lanczos method (FTLM) up to $N=27$ provide independent cross-checks and yield the specific-heat curves in \figref[c,d]{fig:sm-thermodynamics}. Specifically, FTLM solves symmetry sectors up to dimension $4096$ exactly and deflates $64$--$128$ states in larger sectors using $64$ random probes and $180$ Lanczos steps~\cite{Jaklic1994Lanczos}.

At the threshold residual energy density $\varepsilon=0.01\,J_{\mathrm{NN}}$, the $N=36$ grand-canonical curves in \figref[a]{fig:sm-thermodynamics} yield $T_{\mathrm{eff}}(0.01\,J_{\mathrm{NN}})=0.11\,J_1$ on the square $J_1$--$J_2$ lattice, $0.16\,J$ on the triangular lattice, and $0.11\,J$ on kagome. On kagome, $1\,\mu\mathrm{s}$ ramps reach a residual energy density $\varepsilon\approx 6\times 10^{-4}\,J$ at $N=90$, corresponding to $T_{\mathrm{eff}}\approx 0.02\,J$ in both grand-canonical and $S^z_{\mathrm{tot}}=0$ ensembles, well below the ${\approx}0.55\,J$ staggered-ramp floor in Rydberg arrays~\cite{Fitzner2026Thermometry}. In \figref[b]{fig:sm-thermodynamics}, kagome retains far more low-temperature entropy $s(T)/\ln 2$ than the gapped square VBC and ordered triangular lattice because of its dense manifold of low-lying excitations. On the $N=36$ square and triangular curves, the low-$T$ plateau below $T\approx 0.04\,J_{\mathrm{NN}}$ reflects a finite-size $\mathcal{O}(1/N)$ TPQ sampling floor.

This low-energy excitation contrast also governs the equilibrium zero-field specific heat $c_V(T)\equiv C(T,h=0)/N$, where $C(T,h)$ is the constant-field extensive heat capacity at effective magnetic field~$h$. Square $J_1$--$J_2$ and triangular magnets release their entropy in sharp $c_V(T)$ peaks near $T\approx 0.2\,J_{\mathrm{NN}}$ and drop steeply at lower $T$, whereas kagome spreads its thermal weight into a broad bulk peak near $T\approx 0.5\,J$. Below this bulk peak, kagome clusters up to $N=27$ show strong even--odd finite-size effects: even-$N$ clusters develop a low-$T$ peak tied to $\Delta S^z=\pm 1$ spin gaps that is absent at odd $N=27$ and suppressed in the $S^z_{\mathrm{tot}}=0$ sector, see \figref[c,d]{fig:sm-thermodynamics}. Because these spin-gap peaks obscure the low-$T$ behavior, small-cluster ED and FTLM cannot resolve the bulk scaling, and probing that regime requires the larger-array calorimetry of \smsec{sec:sm-calorimetry}.

\section{Square-to-triangular crossover, spectral protocol, and anisotropic chains}\label{sec:sm-lines-ab}

Static order parameters along Line~A and zigzag exchange cancellation along Line~B explain the crossover features in main-text \figref[a,b]{fig:spinons}. Our linear-response readout and Krylov spectral protocol apply to all panels of main-text \figref{fig:spinons}.

\subsection{Line~A crossover from valence-bond crystal to \texorpdfstring{$120^\circ$}{120 deg} order}\label{sec:sm-order-lineA}

\begin{figure}[tbp]
    \centering
    \includegraphics[width=\columnwidth]{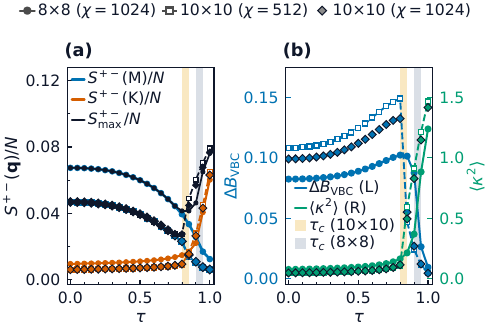}
    \caption{\label{fig:sm-lineA-order}\textbf{Equal-time order parameters along Line~A.} Tuning $\tau$ drives a crossover from a plaquette VBC at $\tau=0$ to $120^\circ$ chiral order at $\tau=1$ in open-boundary DMRG. Filled circles denote $8\times 8$ clusters at $\chi=1024$, whereas open squares and diamonds denote $10\times 10$ clusters at $\chi=512$ and $1024$, respectively. Vertical shaded bands mark the steepest-drop $\tau_c$ intervals of $\Delta B_{\mathrm{VBC}}$, spanning $[0.90,0.95]$ on $8\times 8$ and $[0.80,0.85]$ on $10\times 10$. (a)~N\'eel $S^{+-}(\mathrm{M})/N$, $120^\circ$ $S^{+-}(\mathrm{K})/N$, and peak $S^{+-}_{\max}/N \equiv \max_{\mathbf{q}} S^{+-}(\mathbf{q})/N$. (b)~Interior plaquette dimerization $\Delta B_{\mathrm{VBC}}$ on the left axis and squared staggered vector chirality $\langle\kappa^2\rangle$ on the right axis.}
\end{figure}

Along the Line~A sweep $\tau\in[0,1]$ of \eqnref{eq:sm-lineA}, we evaluate the static spin structure factor, interior plaquette dimerization, and squared staggered vector chirality
\begin{equation}
\begin{aligned}
\frac{S^{\alpha}(\mathbf{q})}{N} &= \frac{1}{N^2}\sum_{ij}\cos(\mathbf{q}\cdot\mathbf{r}_{ij})\,\mathrm{Re}\langle O_i^{\alpha\dagger} O_j^\alpha\rangle,\\
\Delta B_{\mathrm{VBC}} &= \sqrt{\delta B_x^2 + \delta B_y^2},\\
\langle\kappa^2\rangle &= \frac{1}{N_\triangle^2}\Big\langle\Big(\sum_\triangle s_\triangle\kappa_\triangle\Big)^2\Big\rangle,
\end{aligned}
\label{eq:sm-order-lineA}
\end{equation}
where $O_i^{zz}=S_i^z$, $O_i^{+-}=S_i^-$, and $\mathbf{r}_{ij}=\mathbf{r}_i-\mathbf{r}_j$. Here $\delta B_{x,y}$ measure bond-alternation amplitudes of $B_b=S_i^x S_j^x+S_i^y S_j^y$ along interior $x$ and $y$ rows, while $\kappa_\triangle = 2\sum_{\langle ij\rangle\in\triangle}(S_i^x S_j^y - S_i^y S_j^x)$ is summed counterclockwise with sublattice sign $s_\triangle=\pm 1$ over all $N_\triangle$ elementary triangles.

Throughout the sweep, we track momenta in fixed reduced coordinates $(q_1,q_2)=(\mathbf{q}\cdot\mathbf{a}_1,\mathbf{q}\cdot\mathbf{a}_2)$ while the angle between the primitive vectors shears from $90^\circ$ at $\tau=0$ to $120^\circ$ at $\tau=1$, where $\mathbf{a}_{1,2}=(\tfrac{1}{2},\pm\tfrac{\sqrt{3}}{2})$. Up to a reciprocal lattice vector, this shear maps the reduced $(q_1,q_2)$ points $\mathrm{K}=(2\pi/3,2\pi/3)$, $\mathrm{M}=(\pi,\pi)$, and $\mathrm{X}=(\pi,0)$ onto the $\tau=1$ Cartesian $120^\circ$ corner $\mathrm{K}=(4\pi/3,0)$, edge midpoint $\mathrm{M}=(0,2\pi/\sqrt{3})$, and sheared midpoint $\mathrm{M}'=(\pi,\pi/\sqrt{3})$, see main-text \figref[a]{fig:spinons}.

At $\tau=0$, robust $\Delta B_{\mathrm{VBC}}$ and size-suppressed $S^{+-}(\mathrm{M})/N$ mark the plaquette VBC~\cite{Gong2014Plaquette,Chan2023Plaquette}. Above $\tau\approx 0.7$, $S^{+-}_{\max}/N$ shifts away from $\mathrm{M}$ as $\Delta B_{\mathrm{VBC}}$ collapses, while $S^{+-}(\mathrm{K})/N$ and $\langle\kappa^2\rangle$ rise across $\tau_c\approx 0.8$--$0.95$. Between $8\times 8$ and $10\times 10$, the steepest drop of $\Delta B_{\mathrm{VBC}}$ shifts by $\Delta\tau_c\approx 0.1$, see \figref{fig:sm-lineA-order}. At $\tau=0.85$ on $10\times 10$, doubling the bond dimension from $\chi=512$ to $1024$ still changes $\Delta B_{\mathrm{VBC}}$ and $\langle\kappa^2\rangle$ by $14$--$20\%$ and reduces the steepest slope of $\Delta B_{\mathrm{VBC}}$ by ${\sim}25\%$. These finite-size and truncation drifts leave the competing transition scenarios indistinguishable on clusters up to $N=100$.

\subsection{Two-time correlator readout and spectral protocol}\label{sec:sm-readout-bulk}

The zero- and finite-temperature spectra in main-text Figs.\,\ref{fig:spinons} and \ref{fig:finiteT} follow from the two-time correlators $C^{zz}_{ij}(t)=\langle S^z_i(t)S^z_j(0)\rangle$, $C^{+-}_{ij}(t)=\langle S^+_i(t)S^-_j(0)\rangle$, and $C^{-+}_{ij}(t)=\langle S^-_i(t)S^+_j(0)\rangle$ through the dynamical structure factors
\[
S_\alpha(\mathbf{q},\omega)=\frac{1}{N}\sum_{i,j}\int_{-\infty}^\infty dt\,e^{i(\omega t-\mathbf{q}\cdot\mathbf{r}_{ij})}C^\alpha_{ij}(t)
\]
for $\alpha\in\{zz,+-,-+\}$, where subscripts distinguish them from the static structure factors $S^\alpha(\mathbf{q})$ in \eqnref{eq:sm-order-lineA}. The antisymmetric dynamical susceptibilities are
\begin{equation}
\begin{aligned}
\chi''_{zz}(\mathbf{q},\omega)&=\frac{1}{2}\bigl[S_{zz}(\mathbf{q},\omega)-S_{zz}(-\mathbf{q},-\omega)\bigr],\\
\chi''_{+-}(\mathbf{q},\omega)&=\frac{1}{2}\bigl[S_{+-}(\mathbf{q},\omega)-S_{-+}(-\mathbf{q},-\omega)\bigr].
\end{aligned}
\label{eq:sm-chi-def}
\end{equation}
Equivalently, $\chi''_\alpha(\mathbf{q},\omega)$ is the Fourier transform of the commutator $\tfrac{1}{2}\langle[O_i^{\alpha\dagger}(t),O_j^\alpha(0)]\rangle$ for $\alpha\in\{zz,+-\}$, with $O_i^{\alpha}$ from \eqnref{eq:sm-order-lineA}. On superconducting hardware, a weak longitudinal pulse $e^{-i\theta S^z_j}$ on site~$j$ followed by free evolution for time~$t$ shifts $\langle S^z_i(t)\rangle$ by $\delta\langle S^z_i(t)\rangle = 2\theta\,\mathrm{Im}\,C^{zz}_{ij}(t)+\mathcal{O}(\theta^2)$, directly probing the linear-response commutator for $\chi''_{zz}$. Similarly, a weak in-plane rotation $e^{-i\theta S^x_j}$ followed by $X$/$Y$ readout accesses the in-plane commutator for $\chi''_{+-}$. Combining these commutator protocols with symmetric anticommutator measurements reconstructs the full correlators $C^\alpha_{ij}(t)$ for detailed-balance thermometry in \smsec{sec:sm-calorimetry-protocol}~\cite{Knap2013Probing,Andersen2025Thermalization}.

To isolate bulk excitations in main-text \figref{fig:spinons}, we sum pulses over the $N_{\mathrm{bulk}}$ interior sites~$j$, excluding the outer unit-cell ring, read out across all cluster sites~$i$, and normalize by $N_{\mathrm{bulk}}$. Starting from open-boundary $S^z_{\mathrm{tot}}=0$ DMRG ground states at bond dimension $\chi=1024$ and singular-value cutoff $10^{-10}$, we evaluate the spectra via a one-site tangent-space Krylov expansion of dimension $200$, increased to $400$ at the isotropic kagome point $J_{\mathrm{inter}}/J_{\mathrm{intra}}=1$~\cite{Kovalska2026Tangent}. The resulting spectra match exact open-chain Jordan--Wigner results at $\lambda=0$ to $<10^{-3}$ relative error and exact isolated-trimer spectra at $J_{\mathrm{inter}}=0$.

Discrete spectral poles at frequencies $\omega_n$ are broadened with antisymmetrized Lorentzians $L_\eta(\omega-\omega_n)-L_\eta(\omega+\omega_n)$, where $L_\eta(x)=(\eta/\pi)/(x^2+\eta^2)$. Main-text \figref[a]{fig:spinons} plots the rescaled frequency $(1+\tau)\omega/J_1$ so the $\tau=1$ endpoint of Line~A aligns with $\omega/J=2\omega/J_1$ on Line~B. Keeping the plotted half-width fixed at $0.048$ sets the physical Lorentzian half-width to $\eta=0.048\,J_1/(1+\tau)$ on Line~A and $\eta=0.048\,J$ on Lines~B and~C, where $J\equiv J_{\mathrm{intra}}$. In the kagome inset, this width narrows to $\eta=0.015\,J$. Each two-dimensional spectral panel in main-text \figref{fig:spinons} and \figref[a]{fig:finiteT} is normalized to unit path-averaged spectral weight over its plotted frequency window, whereas main-text \figref[b]{fig:finiteT} plots unnormalized $J\chi''_{+-}(\Gamma,\omega)$.

Increasing the Krylov dimension from $100$ to $200$ changes the spectra by $\le 10\%$ in relative $L^2$ norm, whereas going from $200$ to $400$ shifts the kagome inset by $1.5\%$. At fixed Krylov dimension, doubling the bond dimension from $\chi=512$ to $1024$ varies the longitudinal spectra by $2$--$21\%$ in relative $L^2$ norm and shifts their first frequency moments by $\le 0.02$ in plotted units; on kagome this test uses a smaller $5\times 4$ cluster, and the $\tau=0.8$ panel, tested only with both parameters varied together, changes by $24\%$.

\subsection{Line~B crossover and zigzag exchange cancellation}\label{sec:sm-lineB}

Along Line~B of main-text \figref[b]{fig:spinons}, the frustrated zigzag geometry governs the 1D-to-2D crossover as $J'=\lambda J$ varies from $0$ to $J$. By a $C_3$-equivalent relabeling of the $120^\circ$ primitive vectors, we orient the untuned $J_{\mathrm{diag}}$ chains along $\mathbf{a}_2$ and the interchain zigzag bonds along $\mathbf{a}_1$ and $\mathbf{a}_1+\mathbf{a}_2$. This relabeling exchanges the two midpoint labels of \smsec{sec:sm-order-lineA}, so that the Line~A point $\mathrm{M}$ becomes the interchain midpoint $\mathrm{M}'$ and vice versa; the two are equivalent only at $\lambda=1$. In reduced coordinates $(q_1,q_\parallel)=(\mathbf{q}\cdot\mathbf{a}_1,\mathbf{q}\cdot\mathbf{a}_2)$, $\mathrm{M}=(\pi,\pi)$ lies at $q_\parallel=\pi$ and $\mathrm{M}'=(\pi,0)$ lies at $q_\parallel=0$, with interchain coupling
\begin{equation}
\begin{aligned}
J'(\mathbf{q}) &= 2J'\bigl[\cos q_1 + \cos(q_1+q_\parallel)\bigr]\\
&= 4J'\cos(q_1+q_\parallel/2)\cos(q_\parallel/2).
\end{aligned}
\label{eq:sm-lineB-jprime}
\end{equation}
Although the interchain coupling peaks at $|J'(\mathrm{M}')|=4J'$ for $q_\parallel=0$, it vanishes identically at $q_\parallel=\pi$. This exact cancellation $J'(\mathrm{M})=0$ suppresses leading interchain hybridization at the intrachain zone boundary and protects low-energy $\mathrm{M}$-point weight well into the coupled 2D regime~\cite{Kohno2007Spinons}. Around $\lambda=0.7$, this momentum-selective coupling shifts spectral weight onto the upper arch and opens a mid-spectrum depletion above the surviving lower $\mathrm{M}$-point branch. At $\lambda=1$, the spectrum develops $120^\circ$ magnons whose dispersion is renormalized downward by nearly $50\%$ relative to harmonic spin-wave theory through $\mathcal{O}(1/S)$ corrections~\cite{Chernyshev2009Spin,Ghioldi2015Magnons,Ferrari2019Dynamical}.
\section{Kagome order bounds and finite-temperature spectra}\label{sec:sm-kagome}

Finite-size scaling bounds magnetic and dimer order beneath the kagome continuum of main-text \figref[c]{fig:spinons}, while canonical TPQ spectra and trimer selection rules explain the finite-temperature response in main-text \figref[a,b]{fig:finiteT}. The zero-temperature kagome spectra follow the readout and Krylov protocol of \smsec{sec:sm-readout-bulk}. With unit nearest-neighbor bond length, the extended-zone path $\Gamma$--$\mathrm{M}$--$\mathrm{K}$--$\mathrm{K}'$--$\Gamma'$--$\mathrm{K}'$--$\mathrm{K}$--$\Gamma$ in main-text \figref[c]{fig:spinons} and \figref[a]{fig:finiteT} visits $\Gamma=(0,0)$, $\mathrm{M}=(\pi/2,\pi/(2\sqrt{3}))$, $\mathrm{K}=(2\pi/3,0)$, $\mathrm{K}'=(4\pi/3,0)$, and $\Gamma'=(\pi,\pi/\sqrt{3})$ before returning via the $60^\circ$-rotated points $\mathrm{K}'=(2\pi/3,2\pi/\sqrt{3})$ and $\mathrm{K}=(\pi/3,\pi/\sqrt{3})$ to $\Gamma$.

\subsection{Finite-size bounds on magnetic and dimer order}\label{sec:sm-kagome-order}

\begin{figure}[tbp]
    \centering
    \includegraphics[width=\columnwidth]{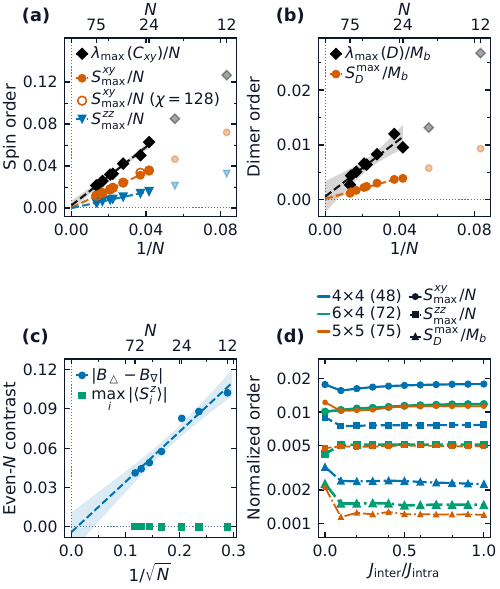}
    \caption{\label{fig:sm-kagome-order}\textbf{Finite-size bounds on kagome magnetic and dimer order.} Open-boundary DMRG calculations at $\chi=512$ span clusters of $N=12$--$75$ sites, with panels~(a)--(c) evaluated at the isotropic point $J_{\mathrm{inter}}=J_{\mathrm{intra}}$. (a)~In-plane spin structure factor $S^{xy}_{\max}/N$, longitudinal structure factor $S^{zz}_{\max}/N$, and leading spin-correlation eigenvalue $\lambda_{\max}(C_{xy})/N$ versus $1/N$, including open circles for $\chi=128$ convergence checks of $S^{xy}_{\max}/N$. (b)~Connected dimer structure factor $S_D^{\max}/M_b$ and leading dimer-correlation eigenvalue $\lambda_{\max}(D)/M_b$ versus $1/N$. In panels~(a) and~(b), dashed lines show linear $1/N$ fits over $N\ge 24$ with shaded $95\%$ confidence bands, while faded markers show the excluded $N<24$ clusters. (c)~Triangle bond contrast $|B_\triangle-B_\nabla|$ and local polarization $\max_i|\langle S_i^z\rangle|$ versus $1/\sqrt{N}$ on even-$N$, $S^z_{\mathrm{tot}}=0$ clusters, with a linear $1/\sqrt{N}$ fit and $95\%$ confidence band for $|B_\triangle-B_\nabla|$. (d)~Normalized $S^{xy}_{\max}/N$, $S^{zz}_{\max}/N$, and $S_D^{\max}/M_b$ across $J_{\mathrm{inter}}/J_{\mathrm{intra}}\in[0,1]$ on $4\times 4$, $6\times 4$, and $5\times 5$ unit-cell clusters with $N=48$, $72$, and~$75$ sites.}
\end{figure}

To test whether the kagome continuum of main-text \figref[c]{fig:spinons} conceals weak magnetic or dimer order, we evaluate equal-time spin and connected dimer observables via open-boundary DMRG at $\chi=512$ and singular-value cutoff $10^{-10}$. These calculations span open $N_x\times N_y$ unit-cell clusters of $N=3N_x N_y$ sites from $2\times 2$ at $N=12$ to $5\times 5$ at $N=75$. Increasing $\chi$ from $256$ to $512$ changes spin observables by $\le 2.1\%$ and dimer observables by $\le 7.7\%$. We extract the peak spin structure factors $S^{xy}_{\max}/N\equiv S^{+-}_{\max}/N$ and $S^{zz}_{\max}/N$ from \eqnref{eq:sm-order-lineA}. To probe dimer order, we use local bond operators $B_b=S_i^x S_j^x+S_i^y S_j^y$ on the $M_b$ cluster bonds $b=(i,j)$, defining the in-plane spin correlation matrix $C_{xy}$, connected dimer correlation matrix $D$, and connected dimer structure factor $S_D^{\max}/M_b$ as
\[
\begin{aligned}
(C_{xy})_{ij}&=\langle S_i^x S_j^x+S_i^y S_j^y\rangle,\\
D_{bb'}&=\langle B_b B_{b'}\rangle-\langle B_b\rangle\langle B_{b'}\rangle,\\
S_D^{\max}/M_b&=\max_{\mathbf{q}} M_b^{-2}\sum_{b,b'}\cos(\mathbf{q}\cdot\mathbf{r}_{bb'})D_{bb'},
\end{aligned}
\]
where $\mathbf{r}_{bb'}$ is the displacement between the midpoints of bonds~$b$ and~$b'$. From $C_{xy}$ and $D$, we also extract the leading eigenvalues $\lambda_{\max}(C_{xy})/N$ and $\lambda_{\max}(D)/M_b$. At the isotropic Line~C point $J_{\mathrm{inter}}=J_{\mathrm{intra}}$ of \smsec{sec:sm-lattices-paths}, excluding only the $N=12$ and $18$ two-leg strips while retaining $4\times 2$ at $N=24$, linear $1/N$ extrapolations over $N\ge 24$ place every spin and connected dimer intercept within $3\times 10^{-3}$ of zero, consistent with vanishing order at $95\%$ confidence, see \figref[a,b]{fig:sm-kagome-order}.

On even-$N$ clusters in the $S^z_{\mathrm{tot}}=0$ sector, spin-flip symmetry keeps the local polarization $\max_i|\langle S_i^z\rangle|$ negligible; odd-$N$ clusters are excluded from this check because an unpaired spin-$1/2$ induces edge polarization. With $B_\triangle$ and $B_\nabla$ denoting the cluster-averaged bond energies $\langle B_b\rangle$ on up and down triangles, their contrast $|B_\triangle-B_\nabla|$ vanishes linearly with the perimeter-to-area ratio $1/\sqrt{N}$ because symmetry breaking between up and down triangles is confined to the open perimeter. Across $J_{\mathrm{inter}}/J_{\mathrm{intra}}\ge 0.1$, all normalized spin and dimer observables decrease steadily with $N$ up to $N=75$ and depend weakly on the breathing ratio. These finite-size bounds rule out strong magnetic or dimer order down to a squared ordered moment $m_{\mathrm{ord}}^2\sim S^{xy}_{\max}/N\lesssim 0.01$, see \figref[c,d]{fig:sm-kagome-order}.

\subsection{Finite-temperature spectra and trimer selection rules}\label{sec:sm-kagome-finiteT}

We compute the finite-temperature spectra of main-text \figref[a,b]{fig:finiteT} via canonical $S^z_{\mathrm{tot}}=0$ TPQ evolution on the twelve-unit-cell $C_6$ kagome torus of $N=36$ sites at the isotropic point, with $J\equiv J_{\mathrm{intra}}$~\cite{Sugiura2012Thermal}. We cool initial random states with second-order Suzuki--Trotter steps at $\Delta\beta\le 0.02/J$ and evolve them to $t=120/J$ at step $\Delta t=0.5/J$ using a fourth-order decomposition over alternating layers of disjoint up- and down-triangle interactions. To control low-temperature sampling variance, we average five random realizations for $T\le 0.1\,J$ and one for $T\ge 0.2\,J$, applying Gaussian windowing at ${\approx}0.04\,J$ resolution in \figref[a]{fig:finiteT} and Hann windowing at ${\approx}0.05\,J$ resolution in \figref[b]{fig:finiteT}.

To quantify the projection error of these $N=36$ canonical $S^z_{\mathrm{tot}}=0$ TPQ runs relative to the grand-canonical ensemble, we use benchmarks on periodic $N=12$--$24$ clusters. At $T=0.05$--$0.10\,J$, where the low-frequency $\Gamma$-point signal of main-text \figref[b]{fig:finiteT} peaks, canonical projection underestimates the integrated spectral weight $\int_0^{0.4\,J}(d\omega/\pi)\chi''_{+-}(\Gamma,\omega)$ by $20$--$64\%$. The deficit shrinks monotonically with~$N$, so the $N=36$ curves act as conservative lower bounds on the grand-canonical low-frequency weight.

In contrast to that collective low-frequency peak, the higher-temperature feature near $\omega\approx 1.2\,J$ in main-text \figref[b]{fig:finiteT} arises from a thermally activated intratrimer transition. An isolated XY trimer with coupling $J$ hosts chiral $E$ ground doublets with $|S^z_{\mathrm{tot}}|=1/2$ at energy $-J/2$, a symmetric $A_1$ multiplet with $|S^z_{\mathrm{tot}}|=3/2$ at energy $0$, and an upper $A_1$ doublet with $|S^z_{\mathrm{tot}}|=1/2$ at energy $+J$. Because $S^\pm_\Gamma=S^\pm_{\mathrm{tot}}/\sqrt{3}$ transforms as $A_1$ under $C_3$, $E\to A_1$ transitions at $\Gamma$ are forbidden, while degenerate $E\to E$ transitions within the ground manifold are elastic at $\omega=0$. The isolated-trimer susceptibility $\chi''_{+-}(\Gamma,\omega)$ therefore vanishes identically at $T=0$. Thermally populating the $|S^z_{\mathrm{tot}}|=3/2$ multiplet activates the $A_1\to A_1$ excitation at $\omega=J$, which intertrimer coupling $J_{\mathrm{inter}}$ shifts upward to ${\approx}1.2\,J$.
\section{Tensor-network breakdown at finite temperature}\label{sec:sm-horizon}

On two-dimensional kagome arrays, one-dimensional matrix product states break down at finite temperature: imaginary-time cooling fails to converge the low-temperature specific heat on wide strips, while real-time evolution hits the short validity-time horizon underlying main-text \figref[c]{fig:finiteT}.

\subsection{Imaginary-time thermofield-double cooling barrier}\label{sec:sm-tn-breakdown}

\begin{figure}[tbp]
    \centering
    \includegraphics[width=\columnwidth]{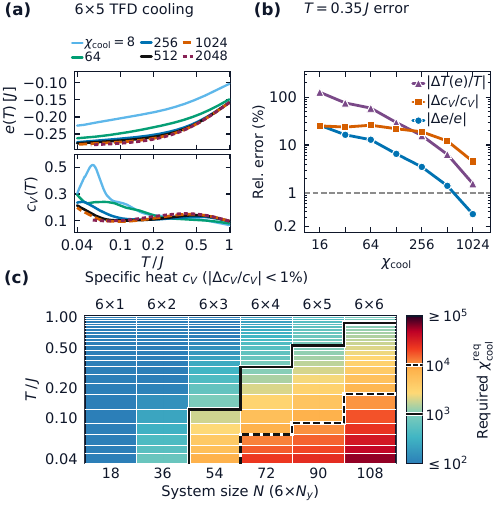}
    \caption{\label{fig:sm-tfd-cv-breakdown}\textbf{Energy convergence versus specific-heat breakdown in thermofield-double cooling.} Imaginary-time thermofield-double cooling on $6\times N_y$ open kagome strips spanning $N=18$--$108$ sites up to $\chi_{\mathrm{cool}}=2048$. (a)~Cooling traces on the $6\times 5$, $N=90$ strip showing energy density $e(T)$ on top and specific heat $c_V(T)$ below for $\chi_{\mathrm{cool}}=8$--$2048$, with low-$T$ truncation upturns in $c_V(T)$ at smaller $\chi_{\mathrm{cool}}$. (b)~Relative errors $|\Delta e/e|$, $|\Delta T(e)/T|$, and $|\Delta c_V/c_V|$ on $6\times 5$ at $T=0.35\,J$ referenced to $\chi_{\mathrm{cool}}=2048$; the dashed line marks $1\%$. (c)~Required bond dimension $\chi_{\mathrm{cool}}^{\mathrm{req}}$ for $|\Delta c_V/c_V|<1\%$ across $6\times 1$--$6\times 6$ with solid $1024$ and dashed $10^4$ contours.}
\end{figure}

To access zero-field thermal observables without sampling, we prepare ancilla-purified thermofield-double (TFD) states by cooling infinite-temperature physical--ancilla singlets to inverse temperature $\beta=1/T$ via imaginary-time TDVP~\cite{Karrasch2012Finite}. We evolve $6\times N_y$ open kagome strips covering $N=18$--$108$ sites up to bond dimension $\chi_{\mathrm{cool}}=2048$ using step size $\Delta\beta\le 0.05/J$ and singular-value cutoff $10^{-12}$; the $\chi_{\mathrm{cool}}=2048$ traces terminate at $T\approx 0.053\,J$ on $6\times 5$ and $T=0.20\,J$ on $6\times 6$, both well below their $1\%$ specific-heat breakdown temperatures. On the $6\times 5$ strip at $T=0.35\,J$, the relative error in energy density $e(T)=E(T)/N$ referenced to $\chi_{\mathrm{cool}}=2048$ falls from $12.9\%$ at $\chi_{\mathrm{cool}}=64$ to $3.5\%$ at $\chi_{\mathrm{cool}}=256$. Differentiating $e(T)$ for the per-site specific heat $c_V(T)\equiv C(T,0)/N=-\beta^2\,\partial_\beta e$, however, amplifies small truncation ripples by $\beta^2$ into spurious low-$T$ upturns. Thermometry from $e(T)$ likewise magnifies energy errors by $|\Delta T(e)/T|\approx [|e|/(Tc_V)]\,|\Delta e/e|$. At $T=0.35\,J$, $|\Delta T(e)/T|$ is ${\sim}4.5$ times $|\Delta e/e|$, whereas $|\Delta c_V/c_V|$ overtakes the energy error for $\chi_{\mathrm{cool}}\ge 32$ and exceeds it by more than an order of magnitude at $\chi_{\mathrm{cool}}=1024$, with $4.5\%$ versus $0.36\%$, see \figref[a,b]{fig:sm-tfd-cv-breakdown}.

We quantify this low-temperature breakdown from pairwise comparisons $|[c_V(2\chi_{\mathrm{lo}})-c_V(\chi_{\mathrm{lo}})]/c_V(\chi_{\mathrm{lo}})|<1\%$ between doubled bond dimensions. For each strip width, we determine the lowest converged temperature envelope $T_{\min}(\chi_{\mathrm{lo}})$ across $\chi_{\mathrm{lo}}\ge 64$ for $N_y\ge 2$ and across all pairs that cross the $1\%$ threshold within our simulated temperature window on $6\times 1$. We fit $T_{\min}(\chi_{\mathrm{lo}})\propto\chi_{\mathrm{lo}}^{-\gamma_{\mathrm{cool}}}$ in log--log space and invert this scaling to obtain $\chi_{\mathrm{cool}}^{\mathrm{req}}(T)\propto T^{-1/\gamma_{\mathrm{cool}}}$. The required bond dimension rises steeply with strip width: for $N_y\ge 3$, where $\gamma_{\mathrm{cool}}\approx 0.63$--$0.78$, $\chi_{\mathrm{cool}}^{\mathrm{req}}$ exceeds $10^4$ on $6\times 6$ at low temperature, far beyond our $\chi_{\mathrm{cool}}=2048$ ceiling, see \figref[c]{fig:sm-tfd-cv-breakdown}.

\subsection{Real-time horizon and extrapolation uncertainties}\label{sec:sm-horizon-extrap}

\begin{figure}[tbp]
    \centering
    \includegraphics[width=\columnwidth]{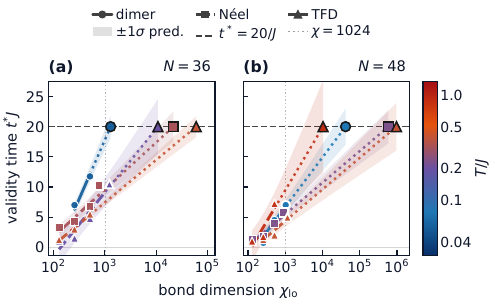}
    \caption{\label{fig:sm-tstar-chi-N}\textbf{Validity-time extrapolations supporting the one-dimensional tensor-network horizon.} Correlator validity times $t^*(\chi_{\mathrm{lo}})$ underlying main-text \figref[c]{fig:finiteT} for representative dimer, N\'eel, and TFD trajectories at (a)~$N=36$ and (b)~$N=48$, colored by $T/J$ or $T_{\mathrm{eff}}/J$. Linear fits in $\log_2\chi_{\mathrm{lo}}$ over uncensored $\chi_{\mathrm{lo}}\le 1024$ points, left of the vertical dotted line, extrapolate via dotted extensions to the horizontal dashed target $t^*=20/J$, with black-outlined markers giving $\chi_{\mathrm{req}}$ and shaded $\pm 1\sigma$ prediction bands. Right-censored $t^*>20/J$ pairs are excluded from fits, while $t^*=0$ points enter fits without display.}
\end{figure}

Post-ramp pure states prepared via the dimer and N\'eel ramps of \smsec{sec:sm-ramps} start at $t=0$ with an extensive thermal half-chain entanglement entropy floor $S_{\mathrm{half}}(0)\approx (N/2)\,s(T_{\mathrm{eff}})$ set by the equilibrium per-site entropy $s(T_{\mathrm{eff}})$. By contrast, purified TFD states begin in an area-law thermal state and accumulate linear real-time entanglement growth $S_{\mathrm{half}}(t)\approx v_E t$ at entanglement velocity $v_E$. Because faithful one-dimensional matrix-product-state representation requires $\chi\gtrsim e^{S_{\mathrm{half}}}$, either entanglement barrier limits accuracy to a validity time $t^*$ that grows only logarithmically with bond dimension, $t^*\propto\log_2\chi$. In real-time TFD simulations, we evolve the ancillas backward under $e^{+iH_{\mathrm{anc}}t}$, where $H_{\mathrm{anc}}$ is an identical copy of $H_{\mathrm{XY}}$ acting on the ancillas, to suppress redundant entanglement growth~\cite{Karrasch2012Finite}. We evaluate longitudinal Pauli correlators $C^\chi_{ij}(t)\equiv\langle\sigma^z_i(t)\sigma^z_j(0)\rangle_\chi$ with $\sigma^z_i=2S^z_i$ matching main-text \figref[c]{fig:finiteT} across $N\in\{18,24,30,36,48\}$ via controlled-bond-expansion one-site TDVP with time step $\Delta t=0.25/J$ at fixed bond dimensions $\chi\le 2048$~\cite{Li2024Time}. Together, both protocols expose an intermediate-$T$ bottleneck: higher $T_{\mathrm{eff}}$ raises $s(T_{\mathrm{eff}})$ and thus the initial floor $S_{\mathrm{half}}(0)$, shortening $t^*$ on pure-state ramps, whereas TFD degrades at low~$T$, see \figref{fig:sm-tstar-chi-N}.

We define the validity time $t^*(\chi_{\mathrm{lo}})$ as the earliest time at which $\max_{i,j}|C^{2\chi_{\mathrm{lo}}}_{ij}(t)-C^{\chi_{\mathrm{lo}}}_{ij}(t)|>10^{-2}$. For each trajectory we fit the uncensored points at power-of-two $\chi_{\mathrm{lo}}$, including points with $t^*=0$, to the line $t^*=m_{\mathrm{fit}}x+b_{\mathrm{fit}}$ with $x\equiv\log_2\chi_{\mathrm{lo}}$. Every fit uses $n\ge 2$ points, and $n\ge 3$ at $N=36$ and~$48$. At the target horizon $t^*=20/J$, the extrapolated requirement is $\chi_{\mathrm{req}}=2^{\hat{x}_{\mathrm{req}}}$ with $\hat{x}_{\mathrm{req}}=(20/J-b_{\mathrm{fit}})/m_{\mathrm{fit}}$. True Schmidt-rank saturation occurs only at the exact ceiling $\chi_{\mathrm{cap}}=2^{\lfloor N/2\rfloor}$ for pure states or $2^N$ with ancillas, so we cap $\chi_{\mathrm{req}}$ at this bound. For a few trajectories the $(1024,2048)$ pair stays within $10^{-2}$ over the full simulated window $t\le 20/J$, which gives a right-censored bound $t^*(1024)>20/J$ and therefore $\chi_{\mathrm{req}}\le 1024$. Yet fits to the $n\ge 3$ points at $\chi_{\mathrm{lo}}\le 512$ extrapolate above this bound and thus overestimate $\chi_{\mathrm{req}}$ for these trajectories: they yield $\chi_{\mathrm{req}}\approx 1.3\times 10^3$ for the $N=36$ dimer ramp at $T_{\mathrm{ramp}}=10/J$, $6.0\times 10^4$ for $N=36$ TFD at $T=0.4\,J$, and $1.0\times 10^4$ for $N=48$ TFD at $T=0.9\,J$. The envelope of main-text \figref[c]{fig:finiteT} retains these fitted values and therefore overestimates $\chi_{\mathrm{opt}}$, defined below, by more than a decade near $N=36$, $T\approx 0.4\,J$ and $N=48$, $T\approx 0.9\,J$; the $N=48$ peak is unaffected, since there $t^*(1024)\le 6/J$. For $n\ge 3$ fits, delta-method propagation of the regression residual standard error $s_{\mathrm{res}}$ gives the $\pm 1\sigma$ prediction uncertainty in decades,
\begin{equation}
\sigma_{\mathrm{pred}}(\log_{10}\chi_{\mathrm{req}}) = \frac{s_{\mathrm{res}}\log_{10}2}{m_{\mathrm{fit}}}\sqrt{1+\frac{1}{n}+\frac{(\hat{x}_{\mathrm{req}}-\bar{x})^2}{S_{xx}}},
\label{eq:sm-horizon-uq}
\end{equation}
where $\bar{x}$ and $S_{xx}$ denote the sample mean and sum of squared deviations of $x$.

To assemble the multi-protocol horizon across temperature, we assign each ramp an effective temperature $T_{\mathrm{eff}}$ via \smsec{sec:sm-finiteT-teff} and smooth $\log_{10}\chi_{\mathrm{req}}$ for each protocol with Gaussian width $0.15$ in $\ln T$. From the resulting single-protocol curves $\chi_{\mathrm{dimer}}$, $\chi_{\mathrm{N\acute{e}el}}$, and $\chi_{\mathrm{TFD}}$, we take the protocol minimum $\chi_{\mathrm{opt}}(N,T)=\min(\chi_{\mathrm{dimer}},\chi_{\mathrm{N\acute{e}el}},\chi_{\mathrm{TFD}})$. Plotted as $\chi_{\mathrm{req}}$ in main-text \figref[c]{fig:finiteT}, this envelope peaks near $2\times 10^6$ at $N=48$ and $T=0.35$--$0.40\,J$. At $N=48$, the median $\pm 1\sigma$ prediction uncertainty from \eqnref{eq:sm-horizon-uq} is ${\sim}1$ decade per protocol, so the peak of $\chi_{\mathrm{opt}}$ stays well above the $\chi=2048$ reached here.
\section{Magnetic calorimetry and thermal transport}\label{sec:sm-calorimetry}

Because superconducting processors lack a crystal lattice, their thermodynamic and transport responses are purely magnetic. Controlled ramps and local excitation pulses can therefore directly probe the low-temperature kagome excitations and 1D-to-2D crossovers introduced in main-text Secs.\,\ref{sec:finiteT} and \ref{sec:outlook}.

\subsection{Constant-field calorimetry and thermometry}\label{sec:sm-calorimetry-protocol}

Along each quasi-adiabatic ramp, conserved total magnetization $M = \langle S^z_{\mathrm{tot}}\rangle$ fixes the magnetization density $m = M/N$, while the ramp duration controls the final energy. Holding the target Hamiltonian static until local observables equilibrate allows $XX$/$YY$ bond measurements to determine the energy density~$e$. Independent thermometry via small-cluster calibration or the internal detailed-balance protocol below then assigns the temperature~$T$ to establish $e(T,m)$. Differentiating $e(T,m)$ across ramp durations gives the constant-magnetization per-site specific heat $c_M(T,m) = C_M/N = (\partial e/\partial T)_m$.

Random computational-$Z$ bitstrings with $N/2 + M$ up spins fix the absolute entropy boundary: each product state has vanishing transverse correlations and zero XY energy, $\langle H_{\mathrm{XY}}\rangle = 0$, so their uniform ensemble realizes the $T = \infty$ state with exact per-site entropy
\[
s(\infty,m) = N^{-1}\ln\binom{N}{N/2+M},
\]
and high-temperature series expansions bridge smoothly from this $T = \infty$ reference down to $T \gtrsim J$. Because unitary evolution conserves~$M$ without coupling to a spin bath at fixed magnetic field, ramps directly measure $c_M(T,m)$ instead of the constant-field specific heat $c_h(T,h) = C(T,h)/N$. Integrating $c_M(T',m)/T'$ downward from $T = \infty$ yields the per-site entropy $s(T,m)$. Across neighboring magnetization sectors, the Helmholtz free energy $f(T,m) = e(T,m) - T s(T,m)$ then determines the effective field $h(T,m) = (\partial f/\partial m)_T$ and isothermal susceptibility $\chi_T = (\partial m/\partial h)_T$, which convert $c_M(T,m)$ to $c_h(T,h)$:
\begin{align}
s(T,m) &= s(\infty,m) - \int_T^\infty \frac{c_M(T',m)}{T'}\,dT', \label{eq:sm-calorimetry-s} \\
c_h(T,h) &= c_M(T,m) + T\chi_T \left(\frac{\partial h}{\partial T}\right)_m^2. \label{eq:sm-calorimetry-ch}
\end{align}
In the thermodynamic limit, spin-flip symmetry gives the zero-field specific heat $c_V(T) \equiv c_h(T,0) = c_M(T,0)$.

Whereas small clusters with $N \le 36$ can be calibrated directly against the exact and typicality baselines of \figref{fig:sm-thermodynamics}, larger arrays of $N \ge 48$ data qubits require internal thermometry. Combining the linear-response commutator of \smsec{sec:sm-readout-bulk} with the symmetric anticommutator reconstructs the full dynamical structure factors $S_{zz}(\mathbf{q},\omega)$, $S_{+-}(\mathbf{q},\omega)$, and $S_{-+}(\mathbf{q},\omega)$ for quantum detailed-balance thermometry~\cite{Knap2013Probing,Andersen2025Thermalization}. Across all magnetization sectors, the longitudinal structure factor obeys $S_{zz}(\mathbf{q},\omega)/S_{zz}(-\mathbf{q},-\omega) = e^{\omega/T}$. Because $S^\pm$ connect neighboring magnetization sectors while free evolution runs under zero-field $H_{\mathrm{XY}}$, the in-plane ratio obeys $S_{+-}(\mathbf{q},\omega)/S_{-+}(-\mathbf{q},-\omega) = e^{(\omega+h)/T}$, reducing to $e^{\omega/T}$ at $m = 0$, up to finite-size corrections of the fixed-$M$ ensemble. The cleanest thermometric window lies around $|\omega| \sim T$: at larger frequencies $|\omega| \gg T$, negative-frequency emission is exponentially suppressed as $e^{-|\omega|/T}$ and falls into readout noise, while at $|\omega| \ll T$ the ratio approaches unity and loses temperature contrast.

\subsection{Thermal conductivity and spin diffusion}\label{sec:sm-transport-diffusion}

To isolate magnetic energy transport, a central one-unit-cell stripe is heated locally and compared against an unheated reference ramp with bond-energy profile $e_{i,\mathrm{bg}}(t)$. Snapshots of $XX$ and $YY$ bond correlators determine the local bond energies $e_i(t) = \tfrac{1}{2}\sum_{j\in\partial i}J_{ij}\langle S_i^x S_j^x + S_i^y S_j^y\rangle(t)$. The background-subtracted signal $\delta e_i(t) = e_i(t) - e_{i,\mathrm{bg}}(t)$ cancels spatially uniform $T_1$ relaxation and dephasing to leading order. On $>200$-transmon arrays, the spatial variance $\Delta x^2(t) \propto t^{\alpha_E}$ of $\delta e_i(t)$ measured before boundary reflections distinguishes ballistic $\alpha_E = 2$, diffusive $\alpha_E = 1$, and subdiffusive $\alpha_E < 1$ transport. In the diffusive regime, the linear growth rate gives the energy diffusivity $D_E(T) = \tfrac{1}{2}\partial_t\Delta x^2$. Multiplying by $c_V(T)$ from \smsec{sec:sm-calorimetry-protocol} then determines the thermal conductivity $\kappa_{\mathrm{eff}} = c_V D_E$ in lattice units and separates mobile spinons from gapped or localized regimes.

The same differential subtraction extends to spin transport across Line~B of \smsec{sec:sm-lattices-paths}: at fixed total magnetization $S^z_{\mathrm{tot}}$, subtracting an unmodulated reference ramp in the same sector from a spatially modulated $\langle S^z_i(t)\rangle$ profile cancels uniform $T_1$ relaxation. The decay of the resulting differential magnetization yields the spin diffusivity $D_s$ and tracks the 1D-to-2D crossover from ballistic chain flow to 2D diffusion as interchain coupling increases.

\end{document}